\documentclass[a4paper,11pt]{article}
\pdfoutput=1
\usepackage[T1]{fontenc}
\usepackage{jheppub}

\usepackage{graphicx}
\usepackage{amsmath,amsfonts,amssymb}
\usepackage{color}
\usepackage{hyperref}
\usepackage{comment}
\usepackage{slashed}
\usepackage{soul}
\usepackage{tabularx}
\usepackage{enumitem}
\usepackage{afterpage}

\usepackage{physics}
\usepackage{xcolor}
\definecolor{linkteal}{rgb}{0.12,0.50,0.50}
\definecolor{linkpurple}{rgb}{0.50,0.12,0.50}
\hypersetup{citecolor=linkteal, linkcolor=linkpurple, urlcolor=linkteal}

\usepackage{caption}
\usepackage{subcaption}

\newcommand{\be}{\begin{equation}} 
\newcommand{\ee}{\end{equation}}
\newcommand{\bea}{\be\begin{aligned}} 
\newcommand{\eea}{\end{aligned}\ee}

\def\lsim{\mathrel{\raise.3ex\hbox{$<$\kern-.75em\lower1ex\hbox{$\sim$}}}}
\def\gsim{\mathrel{\raise.3ex\hbox{$>$\kern-.75em\lower1ex\hbox{$\sim$}}}}

\usepackage{array}
\newcolumntype{C}[1]{>{\centering\let\newline\\\arraybackslash\hspace{0pt}}m{#1}}

\newcommand{\td}{{\rm d}}
\newcommand{\pd}{\partial}

\definecolor{darkblue}{rgb}{0,0,0.5}

\usepackage{placeins}

\makeatletter
\gdef\@fpheader{}
\g@addto@macro\bfseries{\boldmath}
\makeatother

\begin{document}

\title{Bubble hydrodynamics with a conserved particle number}

\author[a,b]{Matti Heikinheimo,}
\emailAdd{matti.heikinheimo@helsinki.fi}
\affiliation[a]{Department of Physics, University of Helsinki, P.O.Box 64, FI-00014 Helsinki, Finland}
\affiliation[b]{Helsinki Institute of Physics, P.O.Box 64, FI-00014 Helsinki, Finland}
\author[c,d]{Martin Vasar,}
\emailAdd{martin.vasar@kbfi.ee}
\affiliation[c]{Keemilise ja bioloogilise f\"u\"usika instituut, R\"avala 10, Tallinn, Estonia}
\affiliation[d]{Institute of Physics, University of Tartu, W. Ostwaldi 1, 50411 Tartu, Estonia}
\author[c]{Hardi Veerm\"ae}
\emailAdd{hardi.veermae@kbfi.ee}

\abstract{The hydrodynamics of expanding bubbles in first-order phase transitions typically assumes a plasma in chemical equilibrium. We show that it changes qualitatively when the particle number is conserved during the transition, as in dark sectors with slow number-changing interactions. We construct the stationary fluid profiles for Bose, Fermi and Boltzmann gases whose particles acquire a mass inside the bubble. If these particles dominate the plasma and are sufficiently heavy, $m \gtrsim 4 T_n$, they cannot enter the bubble. For strong phase transitions, $\alpha > 1/3$, we then find piston-like solutions in which all the plasma is pushed ahead of the wall. This is the hydrodynamic counterpart of the filtering and trapping of dark matter. For weaker phase transitions the bubbles cannot expand steadily in this regime. In chemical equilibrium the flow through the wall persists up to masses that are orders of magnitude larger. We also consider entropy production at the wall and show that the second law of thermodynamics excludes a further range of wall velocities and masses. In contrast, we find that the kinetic energy fraction of the fluid, which sets the gravitational-wave signal, is only weakly sensitive to number conservation, with the strongest effect for bosons.}

\maketitle

\section{Introduction}
\label{sec:intro}

First-order phase transitions in the early Universe proceed through the nucleation, growth and collision of bubbles of the stable phase~\cite{Coleman:1977py, Callan:1977pt, Linde:1980tt, Linde:1981zj, Hindmarsh:2020hop}. They can source a stochastic background of gravitational waves (GWs)~\cite{Witten:1984rs, Hindmarsh:2013xza, Hindmarsh:2015qta, Hindmarsh:2017gnf, Hindmarsh:2019phv}, which is a target of future detectors such as LISA~\cite{Caprini:2015zlo, Caprini:2019egz,Caprini:2024hue}. They can also source the baryon asymmetry of the Universe~\cite{Kuzmin:1985mm, Cohen:1993nk, Morrissey:2012db} and serve as a potential source of primordial black hole dark matter~\cite{Hawking:1982ga, Kodama:1982sf, Liu:2021svg, Gouttenoire:2023naa, Lewicki:2023ioy, Lewicki:2024sfw, Lewicki:2024ghw, Franciolini:2025ztf}. These signatures depend on the velocity of the bubble walls and on the distribution of the released vacuum energy between the walls and the surrounding plasma.

On scales much larger than the mean free path, the plasma around an expanding bubble is described by relativistic hydrodynamics~\cite{Steinhardt:1981ct, Ignatius:1993qn, Kurki-Suonio:1995yaf, Espinosa:2010hh}. Once the wall has reached a terminal velocity, the flow is self-similar and takes the form of a deflagration, a hybrid or a detonation. These profiles determine the fraction of the vacuum energy that is converted into bulk motion of the fluid and thereby the amplitude of the GW signal~\cite{Espinosa:2010hh, Giese:2020rtr, Giese:2020znk}. Conservation laws alone do not fix the wall velocity. It depends on the interactions between the wall and the plasma, which are obtained by solving the Boltzmann equations across the wall~\cite{Moore:1995ua, Moore:1995si, Konstandin:2014zta, Laurent:2022jrs, Ekstedt:2024fyq}. Equivalently, the wall velocity is fixed by entropy production across the wall that results from irreversible non-equilibrium processes~\cite{Ai:2021kak, Ai:2023see, Krajewski:2024zxg}.

The hydrodynamic description usually assumes that the plasma is in chemical equilibrium, so that the number densities follow the local temperature. Chemical equilibrium requires the number-changing processes to be faster than the growth of the bubbles. Kinetic equilibrium is maintained by elastic scatterings, which can be much faster. A plasma can therefore behave as a fluid while its particle number is conserved during the transition. The number density inside the bubble is then fixed by the flux of particles through the wall. As a consequence, the fluid acquires a chemical potential and its equation of state changes.

Several scenarios fall into this regime or are close to it. The required hierarchy of rates arises when the number-changing processes are of higher order in a small coupling than the elastic scatterings, as can happen in weakly coupled dark sectors. It also arises once the number-changing processes have frozen out but kinetic equilibrium is maintained by elastic scattering~\cite{Carlson:1992fn, Bringmann:2006mu, Hochberg:2014dra}. If the particles acquire a mass much larger than the temperature, most of them cannot enter the true vacuum. This filters the dark matter abundance~\cite{Baker:2019ndr, Chway:2019kft} or traps the particles in the false vacuum, where they can form Fermi balls or primordial black holes~\cite{Hong:2020est, Kawana:2021tde, Kawana:2022lba, Baker:2021nyl}. Heavy quarks are similarly compressed in the shrinking pockets of the deconfined phase in confining dark sectors~\cite{Asadi:2021pwo, Asadi:2021yml}. A conserved number also arises from an asymmetry between particles and antiparticles, as in models of asymmetric dark matter~\cite{Petraki:2013wwa, Zurek:2013wia, Baldes:2017rcu} or from a conserved charge such as the baryon number in a first-order QCD transition~\cite{Witten:1984rs, Cline:2025bwe} or in the superheated bubbles that may form in neutron star mergers~\cite{Bea:2024bxu}.

Conserved particle numbers and charges have been included in the description of expanding bubbles in several ways. The filtering and trapping scenarios often rely on a kinetic description, in which a particle crosses the wall only if its momentum is large enough to supply the mass difference~\cite{Baker:2019ndr, Chway:2019kft, Lewicki:2023mik}. The heating of the plasma ahead of the wall has been shown to change the filtered abundance~\cite{Li:2026qvn}. A two-fluid description of dark matter and radiation has also been formulated, in which the dark matter that cannot enter the bubble is either reflected by the wall or converted into radiation~\cite{Wada:2026iux}. The $N$-body simulations of Refs.~\cite{Lewicki:2022nba, Lewicki:2023mik, Krajewski:2024xuz} followed a fixed number of particles and therefore implicitly conserved the particle number. The conservation of the number current at the shock front and its violation at the bubble wall have been used as an additional junction condition to determine the wall velocity~\cite{Yuwen:2024hme}. It has been shown that a conserved charge does not affect the flow when the speed of sound is constant in each phase, as in the bag model~\cite{Bea:2024bxu}. This result was recently extended to general barotropic equations of state. For a degenerate Fermi gas, a conserved charge was further shown to allow the phase behind the wall to be much softer than the phase ahead of it~\cite{Barni:2026ecg}.

In this paper, we extend the hydrodynamic description of expanding vacuum bubbles to fluids with a conserved particle number and the equation of state of a massive ideal gas with Bose--Einstein, Fermi--Dirac or Boltzmann statistics. The speed of sound then depends on the temperature and on the chemical potential, which couples the evolution of the number density to the flow. We determine how number conservation changes the fluid profiles and for which transition strengths and particle masses stationary solutions exist. We find that sufficiently heavy particles cannot enter the bubble. For strong transitions, $\alpha>1/3$, the wall can then act as a \emph{piston} that pushes the plasma ahead of it, and for weaker transitions the bubble cannot expand. We also compute the entropy produced at the bubble wall and at the shock front and the kinetic energy fraction relevant for GW production. In particular, we relate the entropy production to the wall velocity and identify the wall velocities that are excluded by the second law of thermodynamics even though stationary solutions exist. In the numerical examples, the particles in the false vacuum far away from the bubbles are massless and in chemical equilibrium, $\mu_n=0$. The largest effects then arise inside the bubble, where the particles acquire a mass.

The paper is organised as follows. In Sec.~\ref{sec:theory} we review the hydrodynamic description of a scalar field coupled to a plasma with and without particle number conservation, and discuss the matching conditions and the entropy production. In Sec.~\ref{sec:results} we give an overview of the solutions and then discuss the existence of stationary solutions, entropy production, the kinetic energy fraction and the effect of a radiation bath. We conclude in Sec.~\ref{sec:concl}. Dissipative hydrodynamics and the sources of entropy are discussed in Appendix~\ref{app:dissipative}, and the numerical methods are described in Appendix~\ref{app:numerics}. We use natural units with $\hbar=c=k_{\rm B}=1$ and the metric signature $+---$.

\section{Vacuum bubble dynamics}
\label{sec:theory}

Here, we will outline the description of a vacuum bubble, characterised by a scalar field $\phi$, coupled to a thermal plasma. The plasma particles acquire a field-dependent mass $m(\phi)$, so a gradient in $\phi$ exerts a force on them. We split their distribution function into an equilibrium part and a deviation from it, $f = f_{\rm eq} + \delta f$. Here $f_{\rm eq}$ defines the local temperature $T$, chemical potential $\mu$ and 4-velocity $u^\mu$, and $\delta f$ is the departure from local thermal equilibrium (LTE). In the Landau frame, in which $u^\mu$ is the direction of the energy flow, the particle flux 4-vector and the energy-momentum tensor of the fluid are~\cite{DeGroot:1980dk, Csernai:1994xw, Muronga:2003ta}
\begin{subequations}\label{eq:fluid_Landau}
\begin{align}
    n^\mu
    &= n u^\mu + \nu^\mu \,,
    \\
    T_{\rm f}^{\mu\nu}
    &= w u^\mu u^\nu - p g^{\mu\nu} + \tau^{\mu\nu}\,,
\end{align}
\end{subequations}
where $n$ is the particle number density, $p$ is the pressure and $w=\rho+p$ is the enthalpy density, with $\rho$ the energy density in the local rest frame. The particle diffusion current $\nu^\mu$ and the viscous stress tensor $\tau^{\mu\nu}$ are the dissipative terms. They arise from $\delta f$, satisfy $u_\mu\nu^\mu = 0$ and $u_\mu\tau^{\mu\nu}=0$, and vanish in LTE, where the fluid is perfect. To first order in $\delta f$, the entropy flux density is~\cite{Israel:1979wp, Muronga:2003ta}
\be\label{eq:entropy-flux-density}
    s^\mu = su^\mu - \frac{\mu}{T}\nu^\mu \,,
\ee
where $s = (w - \mu n)/T$ is the entropy density. The kinetic-theory background of this decomposition and the equations of motion of the dissipative fluid are given in Appendix~\ref{app:fluid_equations}.

The scalar field $\phi$ interacts with the plasma only through the field-dependent mass $m(\phi)$. Its energy-momentum tensor is
\be
    T^{\mu\nu}_{\phi} = \partial^\mu \phi \partial^\nu \phi + g^{\mu\nu} \left[-\frac{1}{2}(\partial \phi)^2 + V_0(\phi)\right]\,,
\ee
and the field obeys the equation of motion~\cite{Dolan:1973qd, Moore:1995si}
\bea\label{eq:eom_FVB+PP}
    \Box \phi + V_0' 
    + \sum_i \pd_\phi m_i^2(\phi) \int \frac{\td^3 k}{(2\pi)^3} \frac{f_i(\vec k)}{2E} 
    = \Box \phi + V_0' 
    + \sum_i \pd_\phi m_i^2(\phi) \mathcal{I}_i(f_i)
    = 0\,.
\eea
The dynamical equations for the bubble-plasma system follow from the conservation of the total energy-momentum tensor
\be\label{eq:Tmunu_cons}
    \partial_{\mu} T^{\mu\nu} = 0\,, 
\ee
where $T^{\mu\nu} = T^{\mu\nu}_{\phi} + T^{\mu\nu}_{\rm f}$ and the fluid part $T^{\mu\nu}_{\rm f} = T^{\mu\nu}_{\rm eq} + \tau^{\mu\nu}$ splits into the perfect-fluid part $T^{\mu\nu}_{\rm eq} = w u^\mu u^\nu - p g^{\mu\nu}$ from $f_{\rm eq}$ and the dissipative part $\tau^{\mu\nu}$ from $\delta f$.

If the particle number or a charge is conserved, we also have to impose
\be\label{eq:n_cons}
    \partial_\mu n^{\mu} = 0\,.
\ee
This holds exactly for a charge protected by a symmetry~\cite{Bea:2024bxu} or approximately for the particle number of a species whose number-changing processes are slow compared with the bubble dynamics.\footnote{We remark that the cases of charge and particle number conservation differ in their equation of state. For a conserved charge, particles and antiparticles carry opposite chemical potentials, $p\propto\cosh(\mu/T)$, and $n\propto\sinh(\mu/T)$ is the net charge. For a conserved particle number, $p\propto e^{\mu/T}$ (Eq.~\eqref{eq:boltzmann_p}). The two equations of state agree only for $e^{-2\mu/T}\ll1$, i.e.\ $\mu_n\gg T_n$ for a species massless in the symmetric phase. We will focus on a conserved particle number in numerical examples.} The latter requires $\Gamma_{\rm n} \ll \beta \ll \Gamma_{\rm el}$, where $\Gamma_{\rm n}$ and $\Gamma_{\rm el}$ are the rates of the number-changing and of the elastic processes and $\beta^{-1}$ is the duration of the transition. In this case, kinetic equilibrium is maintained, while the particle number does not relax during the growth of the bubbles. In more detail, number-changing processes can be included through a source term in the continuity equation, $\partial_\mu n^\mu = -\Gamma_{\rm n}\,(n-n_{\rm eq})$, where $n_{\rm eq}$ is the number density in chemical equilibrium, $\mu=0$. Number conservation corresponds to $\Gamma_{\rm n}\ll\beta$, and chemical equilibrium, $n=n_{\rm eq}$, to $\Gamma_{\rm n}\gg\beta$. A finite $\Gamma_{\rm n}$ introduces a time scale, so that the flow is no longer self-similar. We therefore compare only these two limits in this paper.

\subsection{Fluid equations}

When the plasma is in local kinetic equilibrium, $\delta f = 0$. This is satisfied wherever the characteristic scales of the macroscopic quantities are much larger than the particles' mean free path. In kinetic equilibrium, the distribution of species $i$ in the rest frame of the fluid is
\be
    f_{i} 
    = \frac{g_i}{\exp\left( (E-\mu_i)/T \right) - \sigma_i}\,,
\ee
where $\sigma_i=1$ for bosons, $\sigma_i=-1$ for fermions and $\sigma_i=0$ for the Boltzmann distribution. Here $\mu_i$ is the chemical potential, and $g_i$ is the number of degrees of freedom. 

When we assume an even more general form $f = f(E)$ in the rest frame, it can be shown that
\bea    \mathcal{I}_i = \int \frac{\td^3 k}{(2\pi)^3} \frac{f_i(E)}{2E} = -\pd_{m_{i}^2} p \,,\label{eq:I_term}
\eea
and consequently the scalar field equation~\eqref{eq:eom_FVB+PP} reduces to 
\be
    \Box \phi + V' = 0, \qquad 
    V(\phi,T,\mu) \equiv V_0(\phi)  - p(\phi, T, \mu).
\ee

In kinetic equilibrium, the pressure is 
\be\label{def:p}
    p \equiv 
    \sum_i \int \frac{\td^3 k}{(2\pi)^3} \frac{{|\vec k|}^2}{3E} f_i(E)
    = -\sum_i \frac{g_i T^4}{2\pi^2}J_{\sigma_i}\left(\frac{m_i(\phi)}{T}, \frac{\mu_i}{T}\right)\,,
\ee
where
\be\label{def:J}
    J_{\sigma}(x,z) 
    = \sigma^{-1} \int_{0}^{\infty} \!\!\td y \,y^2\ln\left( 1 - \sigma e^{ - \sqrt{y^2 + x^2} + z } \right)
\ee
is the thermal function. The thermal function corresponding to a Boltzmann distribution can be obtained by taking the limit $\sigma \to 0$. The pressure plays the role of a thermodynamic potential, and the other thermodynamic quantities are obtained from its derivatives
\bea \label{eq:kin_eq_relations}
    w &= \rho + p = T s + \mu \, n \,, \qquad
    s = \frac{\partial p}{\partial T} \,, \qquad
    n = \frac{\partial p}{\partial \mu} \,,
\eea
where $w$ is the enthalpy density, $s$ the entropy density and $n$ the number density.

Above, $p$ and $w$ are functions of $\phi$, $T$, and $\mu$, that is,  $\pd_\nu p = \pd_\nu \phi \, \pd_\phi p + (w - \mu n) \, \pd_\nu T /T + n \pd_\nu \mu$. This can be used to derive the system's equations of motion starting from Eq.~\eqref{eq:Tmunu_cons}. Using the field equation $\Box\phi + V_0' = \pd_\phi p$, we get 
\bea \label{eq:eom_fluid}
    \pd_t (w \gamma^2) + \frac{1}{r^2}\pd_r(r^2 w \gamma^2 v) - \pd_t p  
    &= - \pd_t \phi \, \pd_\phi p \,, \\
    \pd_t (w \gamma^2 v) + \frac{1}{r^2}\pd_r(r^2 w \gamma^2 v^2) + \pd_r p 
    &= \pd_r \phi \, \pd_\phi p \,.
\eea

If we assume chemical equilibrium, i.e.\ $\mu =0$, the state of the fluid depends on the temperature and the velocity only. The system is then closed by an equation of state $\rho = \rho(p)$. If instead we assume number conservation, $\partial_\mu n^\mu =0$, the chemical potential is non-zero and we need an additional continuity equation, the particle number conservation,
\be\label{eq:eom_fluid_n}
    \pd_t (n \gamma) + \frac{1}{r^2}\pd_r (r^2 n \gamma v) =  0\,,
\ee
which determines the evolution of the number density $n$~\cite{Bea:2024bxu}. This equation does not depend explicitly on the field $\phi$. Thus, the expanding bubble affects the number density only through changes in the equation of state. 

We look for stationary solutions, in which the wall has a terminal velocity $v_w$. The fluid equations and initial conditions contain no intrinsic length scale. The solution is therefore self-similar and all quantities depend only on the scale-invariant coordinate $\xi = r/t$. Away from the wall $\pd_{\mu} \phi = 0$ and the equations of motion read~\cite{landau1959fluidmechanics, Espinosa:2010hh}
\begin{subequations}
\label{eq:fluid_0}
\begin{align}
    (\xi-v)\frac{\pd_\xi \rho}{w} 
    =& \frac{2v}{\xi} + \gamma^2(1-v\xi)\pd_\xi v \,,
    \label{eq:fluid_rho0}\\
    (1-\xi v)\frac{\pd_\xi p}{w} 
    =& \gamma^2(\xi-v)\pd_\xi v \,,
    \label{eq:fluid_p0}\\
    (\xi-v)\frac{\pd_\xi n}{n} 
    =& \frac{2v}{\xi} + \gamma^2(1- v\xi)\pd_\xi v 
    \label{eq:fluid_n0}
\end{align}
\end{subequations}
These equations can be recast in a more convenient form
\begin{subequations}
\label{eq:fluid}
\begin{align}
    \pd_\xi v &= \frac{2v}{\gamma^{2}\xi} \frac{1}{1-\xi v}\left(\frac{\tilde{v}^2}{c_s^2} - 1\right)^{-1}\,,
    \label{eq:fluid_v}
    \\
    \frac{\pd_\xi p}{w} 
    &= \gamma^2 \tilde{v} \pd_\xi v \,,
    \label{eq:fluid_p}
    \\
    \frac{\pd_\xi n}{n}
    &= \frac{2v}{\xi(\xi-v)} + \gamma^2\tilde v^{-1} \pd_\xi v\,,
    \label{eq:fluid_n}
\end{align}
\end{subequations}
where $\tilde{v} \equiv (\xi-v)/(1-\xi v)$ is the fluid's velocity boosted by $\xi$ and $c_s^2 \equiv (\partial p/\partial\rho)_S$ is the adiabatic speed of sound, taken at fixed entropy $S$ of a fluid element. With number conservation the element also keeps its particle number, so $s/n$ is fixed. Without it, chemical equilibrium keeps $\mu=0$ and $c_s^2 = \td p/\td\rho\big|_{\mu=0}$. Since the equation of state can be determined by $p = p(T,\mu)$, given, e.g., by \eqref{def:p} and \eqref{def:J}, we can express the speed of sound explicitly as
\bea
\label{eq:cs2_s/n}
    c_s^2 
    =
    \left.\frac{\partial p}{\partial \rho}\right|_{s/n}
    &=
    \frac{1}{w}
    \begin{pmatrix}
        p_{,T} \\
        p_{,\mu}
    \end{pmatrix}^{T}
    \begin{pmatrix}
        p_{,TT}    & p_{,T\mu} \\
        p_{,\mu T} &  p_{,\mu\mu} 
    \end{pmatrix}^{-1}
        \begin{pmatrix}
        p_{,T} \\
        p_{,\mu}
    \end{pmatrix}\,
    \\
    &= \frac{1}{w} \frac{p_{,TT}n^2 + p_{,\mu\mu}s^2 - 2 p_{,T\mu} s n}{p_{,TT}p_{,\mu\mu} - p_{,T\mu}^2}\,,
\eea
where the comma denotes a derivative.

\begin{figure}[t]
    \centering
    \includegraphics[width=\linewidth]{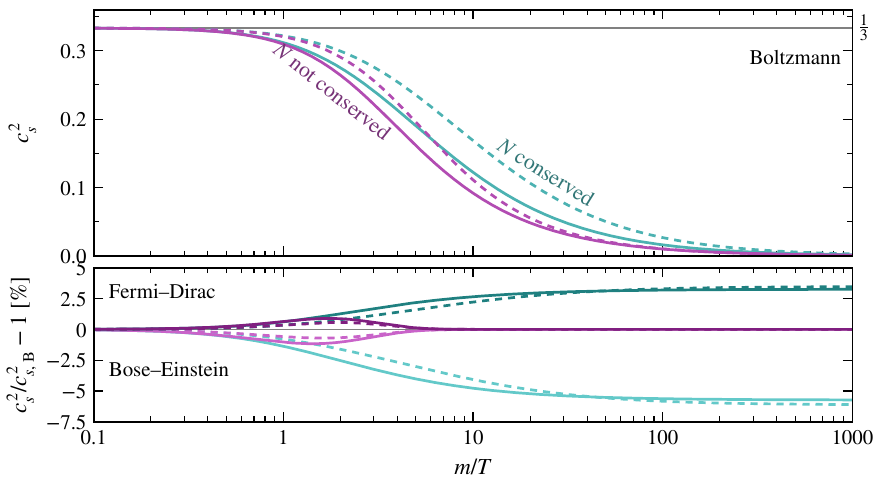}
    \caption{Speed of sound with (teal) and without (purple) particle number conservation, for a single species (solid, $p_R=0$) and with a radiation bath of pressure $p_R=p_\chi$ (dashed). The grey line marks $c_s^2=1/3$. The upper panel corresponds to Boltzmann statistics, Eqs.~\eqref{eq:cs2_single} and~\eqref{eq:cs2_bath}. The lower panel shows the relative difference of Fermi--Dirac (darker shades) and Bose--Einstein (lighter shades) statistics from the Boltzmann result, computed from Eq.~\eqref{eq:cs2_moments}. With number conservation the chemical potential is fixed by the entropy per particle of the massless undisturbed plasma at $\mu_n=0$, which is $s/n=4\zeta(4)/\zeta(3)$ for bosons and $14\zeta(4)/(3\zeta(3))$ for fermions.}
    \label{fig:cs}
\end{figure}

We stress that the condition $\pd_\xi(s/n)=0$ is not imposed by hand, that is, it is contained in the equations of motion. Since away from the discontinuities the latter imply entropy conservation (Appendix~\ref{app:entropy}), $s$ satisfies the same continuity equation~\eqref{eq:fluid_n} as $n$, meaning that $\pd_\xi s/s = \pd_\xi n/n$ and thus $s \propto n$. Since $c_s$ depends on both $T$ and $\mu$, Eq.~\eqref{eq:fluid_v} no longer decouples from Eq.~\eqref{eq:fluid_n}. The flow and the conserved current are thus coupled, as was noted but left for future work in Refs.~\cite{Mateos:2026moc, Barni:2026ecg}. However, since $s/n$ is constant in each smooth part of the flow, the fluid there follows an adiabat and can still be described by the two coupled equations~\eqref{eq:fluid_v} and~\eqref{eq:fluid_p} with a modified speed of sound. The coupling then enters only through the value of $s/n$, which changes at the bubble wall and at the shock front. Number conservation raises the speed of sound noticeably for $m/T = \mathcal{O}(1$--$100)$, as can be seen in Fig.~\ref{fig:cs}.

The form of the fluid equations that we use in the numerical solution in terms of $T$ and $\mu$ is given in Appendix~\ref{app:numerics}, Eq.~\eqref{eq:app_fluid_Tmu}.

\subsection{Equation of state of a massive ideal gas}
\label{sec:composition}

Below we will consider a scenario in which a particle will acquire a mass $m$ in the phase transition and, as a generalisation, consider the possibility that it is coupled to a radiation bath. Including additional particles with different masses is a straightforward exercise which we will not attempt here for simplicity as we expect the results to remain the same at the qualitative level.

\paragraph{Fluid with a single particle species.} 

Consider a single species with $g$ degrees of freedom. In kinetic equilibrium, the speed of sound~\eqref{eq:cs2_s/n} is determined by moments of the distribution with Pauli blocking/Bose enhancement factors. Defining
\be\label{eq:moments}
    \langle X \rangle \equiv \int \frac{\td^3 k}{(2\pi)^3}\, X\, f\left(1+\sigma f/g\right)\,, \qquad
    \epsilon \equiv \frac{E-\mu}{T}\,, \qquad
    \kappa \equiv \frac{|\vec k|^2}{3ET}\,,
\ee
we have that $n=\langle\kappa\rangle$, $s=\langle\kappa\epsilon\rangle$, $p_{,\mu\mu}=\langle 1\rangle/T$, $p_{,T\mu}=\langle\epsilon\rangle/T$ and $p_{,TT}=\langle\epsilon^2\rangle/T$, so the speed of sound reads
\be\label{eq:cs2_moments}
    c_s^2 =
    \left\{\begin{array}{ll}
        \dfrac{T}{w}\,\dfrac{\langle\epsilon^2\rangle n^2 - 2\langle\epsilon\rangle n s + \langle 1\rangle s^2}{\langle 1\rangle\langle\epsilon^2\rangle - \langle\epsilon\rangle^2}
           &,\quad  \mbox{$N$ conserved}\\[4mm]
        \dfrac{s}{\langle\epsilon^2\rangle}\bigg|_{\mu=0} &,\quad \mbox{$N$ not conserved}
    \end{array}\right.
\ee
These expressions hold for Bose--Einstein, Fermi--Dirac and Boltzmann statistics and are adopted in the numerical treatment of the first two cases.

With Boltzmann statistics ($\sigma = 0$), the thermodynamic quantities can be computed analytically by applying Eq.~\eqref{eq:kin_eq_relations} to the pressure
\be\label{eq:boltzmann_p}
    p = g\,\frac{m^2 T^2 }{2\pi^2} K_2(m/T)e^{\mu/T}\,,
\ee
where $K_n(x)$ is the $n$-th modified Bessel function of the second kind. When deriving other thermodynamic quantities, all Bessel functions can be expressed through two of them, using the identities $K_{n+1} + K_{n-1} = -2K_n'(x)$ and $K_{n+1} - K_{n-1} = (2 n/x)K_{n}$.
The equation of state can be written as
\be\label{eq:eos_Boltz_N}
    \rho 
    = p/\omega \,,
    \qquad 
    n = p/T\,,
    \qquad \mbox{where} \quad
    \omega = \left( \frac{m}{T}\frac{K_3(m/T)}{K_2(m/T)} - 1 \right)^{-1}
\ee
is an effective barotropic index. It is independent of the chemical potential for a Boltzmann fluid and takes values in the range $\omega \in [0,1/3]$. A closed-form expression for the equation of state in terms of $n$ and $p$ (or $T$) is obtained by eliminating $T$ (or $p$). Also, the speed of sound is a function of the temperature alone. With the two definitions given below Eq.~\eqref{eq:fluid}, it reads
\be\label{eq:cs2_single}
    c_s^2 = 
    \left\{\begin{array}{ll}
        \frac{1}{1+\omega^{-1}} 
        \left( 1 - \frac{1}{\omega^{-2} - 3 \omega^{-1} - 3 - (m/T)^2}\right)
           &,\quad  \mbox{$N$ conserved}\\
       \left(3+ \frac{m^2}{T^2}\frac{1}{1+\omega^{-1}}\right)^{-1} &,\quad \mbox{$N$ not conserved}
    \end{array}\right.
\ee
As a sanity check, consider the limiting cases of the equation of state. In the relativistic limit $m \ll T$, $\rho = 3p + \mathcal{O}((m/T)^2)$ and $c_s^2, \omega \to 1/3$, as expected. The non-relativistic limit $m \gg T$ gives $\rho = m n + 3p/2 + \mathcal{O}(T/m)$\footnote{It is easier to see when recasting \eqref{eq:eos_Boltz_N} as $\rho = 3 p + m n K_1(m/T)/K_2(m/T)$.}, $\omega \sim T/m$ and $c_s^2 \sim (5/3)T/m$. The factor 5/3 agrees with the expectation from the theory of non-relativistic monatomic gases. Without particle number conservation, we have $c_s^2 \sim T/m$ instead. Both cases are shown by the solid lines in the upper panel of Fig.~\ref{fig:cs}.

Particle number conservation implies that the entropy per particle
\be
    \frac{s}{n} = 1 + \omega^{-1} - \mu/T \label{eq:s_over_n}
\ee
is constant. It can jump at the bubble wall and at the shock front, as discussed in Sec.~\ref{sec:entropy}, so the constant takes different values on the two sides of a discontinuity. This effectively integrates one of the fluid equations, yielding the chemical potential profile $\mu(T)$. That is, by replacing $\mu \to \mu(T) = T(1 + \omega(T)^{-1} - s/n)$ in the fluid equations \eqref{eq:fluid}, we can eliminate the equation for $n$ and reduce the system away from the discontinuities to a system of two coupled equations, as usual for a barotropic fluid.

\paragraph{Fluid in a radiation bath.} 
The fluid can also be coupled to a radiation bath with energy density
\be
    \rho_R \equiv g_* \frac{\pi^2}{30} T^4\,,
\ee
pressure $p_R = \rho_R/3$ and the effective number of relativistic (bosonic) degrees of freedom $g_*$. We assume that the fluid $\chi$ maintains kinetic equilibrium with this radiation bath. The thermodynamic quantities are then
\be
    \rho = \rho_\chi(T,\mu) + \rho_R(T)\,, \qquad
    p = p_\chi(T,\mu) + \rho_R(T)/3\,, \qquad
    n_{\chi} = \frac{\pd p}{\pd \mu}\,.
\ee
For the general expression~\eqref{eq:cs2_moments}, which includes Bose and Fermi fluids, a radiation bath with pressure $p_R$ adds $4p_R/T$ to $s$, $4p_R$ to $w$ and $12p_R/T$ to $\langle\epsilon^2\rangle$, while $n$, $\langle 1\rangle$ and $\langle\epsilon\rangle$ are unchanged. An analytic form of $c_s^2$ is still possible for a Boltzmann fluid. In this case $\chi$ obeys Eq.~\eqref{eq:eos_Boltz_N} with $n_\chi=p_\chi/T$. The speed of sound then reads
\be\label{eq:cs2_bath}
    c_s^2 = 
    \left\{\begin{array}{ll}
        \frac{1}{1 + \omega_{\chi}^{-1} + 4p_R/p_{\chi}} 
        \left( 1 - \frac{(1 + 4 p_{R}/p_{\chi})^2}{\omega_{\chi}^{-2} - 3 \omega_{\chi}^{-1} - 3 - (m/T)^2 - 12 p_R/p_\chi}\right)
           &,\quad  \mbox{$N$ conserved}\\
       \left(3 + \frac{m^2}{T^2}\frac{1}{1 + \omega_{\chi}^{-1} + 4p_R/p_{\chi}}\right)^{-1} &,\quad \mbox{$N$ not conserved}
    \end{array}\right.
\ee
The dependence on the particle number arises only through the pressure ratio $p_{R}/p_{\chi}$. With $p_{R} \ll p_{\chi}$, we recover \eqref{eq:cs2_single}, while $p_{R} \gg p_{\chi}$ gives $c_s^2 \to 1/3$. The intermediate case $p_R = p_\chi$ is shown by the dashed lines in Fig.~\ref{fig:cs}.

\paragraph{Validity of Boltzmann statistics.}

Unless stated otherwise, we use Boltzmann statistics in what follows, which requires $e^{(m-\mu)/T}\gg 1$. This yields fairly accurate estimates in most cases considered below. Although $\mu$ is set by the dynamics, the second law prevents entering the quantum regime. Since $s/n$ cannot decrease, it stays above its value in the undisturbed plasma, $s/n=4$ for $\mu_n=0$. Eq.~\eqref{eq:s_over_n} then gives $(m-\mu)/T\geq 0$ for $m\ll T$ and $(m-\mu)/T\geq 3/2$ for $m\gg T$. The occupation numbers are therefore largest in the massless undisturbed plasma, where quantum statistics changes $n$ by $+20\%$ for bosons and $-10\%$ for fermions.\footnote{For massless particles $p=g\,T^4\,{\rm Li}_4(\sigma e^{\mu/T})/(\sigma\pi^2)$, $n=g\,T^3\,{\rm Li}_3(\sigma e^{\mu/T})/(\sigma\pi^2)$ and $w=4p$, so that $c_s^2=1/3$. At $\mu=0$ the entropy per particle is $s/n=4\zeta(4)/\zeta(3)\approx 3.60$ for bosons and $14\zeta(4)/(3\zeta(3))\approx 4.20$ for fermions. Since ${\rm Li}_k(\sigma z)/\sigma\to z$ for $\sigma\to 0$, the Boltzmann results $p=nT=gT^4e^{\mu/T}/\pi^2$ and $s/n=4$ are recovered.} The same argument keeps $\mu<m$ for bosons, so that no condensate forms. Only solutions that violate the second law at the wall reach $\mu_-\geq m$, near the upper end of the mass range (Sec.~\ref{sec:existence}).

The effect of quantum statistics on the speed of sound, computed from Eq.~\eqref{eq:cs2_moments}, is shown in the lower panel of Fig.~\ref{fig:cs}. In the relativistic limit the gas is conformal for every statistics. Without number conservation the corrections stay below $1.2\%$ and vanish for $m\gg T$, where the gas at $\mu=0$ is non-degenerate. With number conservation the gas stays mildly degenerate. The factor $5/3\approx 1.67$ of the non-relativistic Boltzmann gas then becomes $1.57$ for bosons and $1.72$ for fermions, so $c_s^2$ in the non-relativistic limit is $5.7\%$ lower for bosons and $3.3\%$ higher for fermions than for the Boltzmann gas.

\subsection{Matching conditions}

The fluid Eqs.~\eqref{eq:fluid_v}--\eqref{eq:fluid_n} must be solved with the following boundary conditions. The velocity $v(\xi)$ vanishes at the centre of the bubble, $\xi=0$, and the plasma far ahead of the bubble is undisturbed. Apart from the trivial solution, no continuous solution satisfies both. We therefore allow jump discontinuities, i.e.\ thin layers whose two sides are related by the conservation laws, which we call matching conditions below.

\begin{figure}
    \centering
    \includegraphics[width=1.0\linewidth]{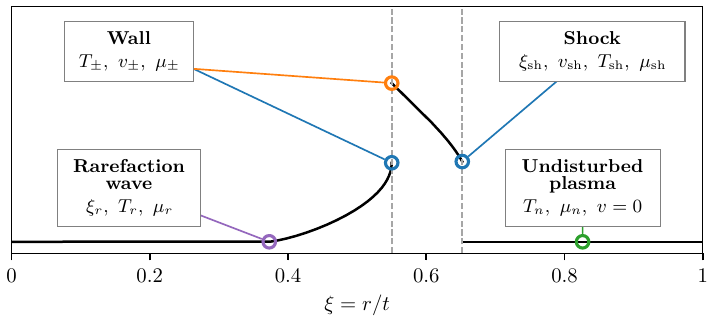}
    \caption{Stationary hybrid profile, showing the known and unknown variables. Deflagrations have no rarefaction wave, and detonations have no shock wave.}
    \label{fig:profile_explanation}
\end{figure}

Depending on the profile type, there can be up to two jump discontinuities, see Fig.~\ref{fig:profile_explanation}. The first one is at the bubble wall $\xi = v_w$, which exists in every solution. The other is a shock front, which forms in the plasma ahead of the wall. Besides the jumps, the fluid can also contain a rarefaction wave behind the wall. The profile types are~\cite{Espinosa:2010hh}, with $v_J$ the Jouguet velocity~\cite{Steinhardt:1981ct}:
\begin{enumerate}
        \item \emph{Deflagration} ($v_w < c_{s,-}$): a discontinuity at the bubble wall and a shock front ahead of it. The fluid behind the wall is at rest, so there is no rarefaction wave.
        \item \emph{Hybrid} ($c_{s,-} < v_w < v_J$): discontinuities at the bubble wall and at the shock front. Unlike a deflagration, there is a rarefaction wave behind the wall, in addition to the shock wave in front of it.
        \item \emph{Detonation} ($v_w > v_J$): a discontinuity at the bubble wall only. There is a rarefaction wave behind the wall and no shock wave. The fluid in front of the wall is at rest.
        \item \emph{Piston} ($\tilde v_+ = 0$): With number conservation a fourth stationary profile appears, in which no fluid crosses the wall and the wall acts as a piston (see Sec.~\ref{sec:existence}). It is similar to a deflagration (or a subcategory of it) as it has a shock front and a discontinuity at the bubble wall and, without particle number conservation, these correspond to deflagrations with a Boltzmann suppressed number density inside the bubble.
\end{enumerate}
Examples of all types are shown in Fig.~\ref{fig:profiles}.

Within the thin layers at the discontinuities the gradients are large and the fluid is not in LTE, so $\delta f$ is not small and one can argue against neglecting dissipative forces there (Appendix~\ref{app:fluid_equations}). However, the layers are much thinner than the bubble and can be treated as infinitesimally wide. Their internal structure is then not needed: the total fluxes of energy, momentum (and number) are constant across a layer, and outside it $\delta f$ is negligible, so the perfect-fluid form of $T_{\rm f}^{\mu\nu}$ and $n^\mu$ can be used on each side.

We denote by $+$ ($-$) the state ahead of (behind) the discontinuity, and by a tilde the quantities in the rest frame of the discontinuity, with $\tilde\gamma = (1-\tilde v^2)^{-1/2}$. At the bubble wall, $v_\pm$ denote the fluid velocities in the frame, in which the centre of the bubble is at rest, so that $\tilde v_\pm = (v_w - v_\pm)/(1 - v_w v_\pm)$. To connect the profiles we use the conservation of the total energy-momentum tensor and, if applicable, the conservation of particle number. Assuming a stationary state with velocities aligned in the $z$-direction, we obtain two conditions from the energy-momentum tensor
$
    \pd_z T^{z0} = \pd_z T^{zz} = 0\,.
$
Integrating over the discontinuity, we obtain two matching conditions
\begin{align}
    w_{-}\tilde{v}_{-}\tilde{\gamma}_{-}^2 =& w_{+}\tilde{v}_{+}\tilde{\gamma}_{+}^2\,,\label{eq:matching_equation_1}\\
    w_{-}\tilde{v}_{-}^2\tilde{\gamma}_{-}^2 + p_{-} =& w_{+}
    \tilde{v}_{+}^2\tilde{\gamma}_{+}^2 + p_{+} - \Delta V_{0}\,. \label{eq:matching_equation_2}
\end{align}
Here $w=\rho+p$ is the enthalpy density. At the bubble wall, $\Delta V_0$ is the difference of the scalar potential between the symmetric and the broken phase. At the shock front the scalar field is constant, so $\Delta V_0 = 0$.

If the particle number is conserved, then we have an additional matching condition~\cite{Bea:2024bxu}
$
    \pd_z n^z = 0\,,
$
which translates to
\be
    n_{-}\tilde{v}_{-}\tilde{\gamma}_{-} = n_{+}\tilde{v}_{+}\tilde{\gamma}_{+}\,. \label{eq:matching_equation_3}
\ee
Equivalently, dividing Eq.~\eqref{eq:matching_equation_1} by Eq.~\eqref{eq:matching_equation_3} gives the relativistic Bernoulli equation~\cite{landau1959fluidmechanics}
\be\label{eq:bernoulli}
    \tilde{\gamma}_{-}w_{-}/n_{-} = \tilde{\gamma}_{+} w_{+}/n_{+}\,,
\ee
which states that the energy carried through the wall per particle is the same on both sides.

We have established the equations governing the wall--fluid system. For the hybrid profile shown in Fig.~\ref{fig:profile_explanation} there are 10 unknowns and 9 equations. With number conservation each of the four chemical potentials adds an unknown and each of the four parts of the profile adds an equation for the particle number, which gives 14 unknowns and 13 equations (see Table~\ref{tab:counting_dof} in Appendix~\ref{app:numerics}). The counting for deflagrations and detonations is analogous. For every profile type the system is one equation short, effectively leaving us the option of treating the wall velocity as a free parameter.

All profile types require a single extra condition to close the system. A common choice is to impose entropy conservation across the wall ($s \tilde{\gamma} \tilde{v} = {\rm const}$, i.e.\ no entropy production)~\cite{Balaji:2020yrx,Ai:2021kak, Ai:2023see, Krajewski:2024gma, Krajewski:2024xuz, Branchina:2025jou}. Alternatively, one can assume ballistic motion across the wall~\cite{Bodeker:2009qy, BarrosoMancha:2020fay, Lewicki:2022nba, Krajewski:2024xuz}. The two choices bound $v_w$ from above and below~\cite{Ai:2024btx}. A complete description of the wall requires a microscopic treatment of the interaction between the fluid and the scalar field~\cite{Eriksson:2025owh, Branchina:2025adj}. No such input is needed at shock fronts, where the scalar field is constant. The matching conditions therefore determine the shock, even though it produces entropy (see Appendix~\ref{app:entropy}).

\subsection{Entropy production at discontinuities}
\label{sec:entropy}

In the smooth parts of the profile the plasma is in LTE and $\phi$ is constant, so that entropy is conserved, $\partial_\mu(su^\mu)=0$, both with number conservation and in chemical equilibrium. Entropy can therefore be produced only in the thin layers at the bubble wall and at the shock front. In the rest frame of a front $j\in\{w,{\rm sh}\}$, the entropy produced per unit area and time is the jump of the entropy flux across it, and the second law of thermodynamics requires
\be\label{eq:Delta_sz_front}
    \Delta s_j \equiv (s\tilde\gamma\tilde v)_{j,-} - (s\tilde\gamma\tilde v)_{j,+} \geq 0\,.
\ee
The jump vanishes when LTE is maintained across the front. It is sourced by particle diffusion and viscosity and, at the bubble wall, by the friction between the scalar field and the plasma. These sources are discussed in Appendix~\ref{app:entropy}. Whichever mechanism produces the entropy, it enters our analysis only through $\Delta s_j$, so that our results do not depend on the microphysics of the fronts.

The two fronts differ in how the jump is determined. At the shock front the scalar field is constant and the jump follows solely from the matching conditions (also known as the Rankine--Hugoniot conditions). For the massless plasma ahead of the wall, the shock front always produces entropy, with and without number conservation and for Boltzmann, Bose--Einstein and Fermi--Dirac statistics, see Eqs.~\eqref{eq:shock_quantum}--\eqref{eq:shock_radiation}. At the bubble wall the jump is not fixed by the matching conditions. Prescribing it closes the system and fixes the wall velocity. When the wall velocity is instead treated as an input, as in Sec.~\ref{sec:results}, the jump follows from the solution and can have either sign (see Fig.~\ref{fig:entropy-per-particle-ratios}).

For a stationary profile the total entropy $S$ of the system grows at a constant rate per unit area of the bubble wall, to which only the two fronts contribute, see Eq.~\eqref{eq:Sdot_fronts}.
We characterise the jump at each front by
\be\label{eq:C_f}
    C_j \equiv \ln\frac{(s\tilde\gamma\tilde v)_{j,-}}{(s\tilde\gamma\tilde v)_{j,+}}\,,
\ee
so that Eq.~\eqref{eq:Sdot_fronts} becomes
\be\label{eq:Sdot_C}
    \frac{\dot S}{4\pi r_w^2}
    = \sum\limits_{j\in\{w,{\rm sh}\}}  \frac{\xi_j^2}{\xi_w^2}\,\frac{(s\tilde\gamma\tilde v)_{j,+}}{\gamma_j}\left(e^{C_j}-1\right).
\ee
Here $r_w = v_w t$ is the radius of the bubble wall and $\gamma_j = 1/\sqrt{1-\xi_j^2}$ is the time dilation factor between the rest frame of the front at $\xi_j$ and the plasma frame. The geometric factor $\xi_j^2/\xi_w^2$ is the area of the front relative to that of the wall. The shock term is absent for detonations.
Fluid elements cross the fronts from large to small $\xi$, so a front produces entropy when $C_j>0$, conserves it when $C_j=0$, and destroys it when $C_j<0$. With number conservation, the particle flux $n\tilde\gamma\tilde v$ is continuous across each front, Eq.~\eqref{eq:matching_equation_3}, and $C_j = \ln\left[(s/n)_{j,-}/(s/n)_{j,+}\right]$ is the jump in the entropy per particle. For Boltzmann statistics without a radiation bath and with a massless plasma ahead of the wall, Eq.~\eqref{eq:s_over_n} implies that the wall does not destroy entropy, $C_w\geq 0$, when 
\be
    \omega_-^{-1} + \mu_+/T_+ - \mu_-/T_- \geq 3\,.
\ee

The second law in the form $\Delta s_j\geq 0$, Eq.~\eqref{eq:Delta_sz_front}, gives $C_j\ge 0$ for every front separately. The global condition $\dot S\geq 0$ is weaker, as it would allow one front to destroy entropy as long as the other produces more. The local bound can, however, be evaded if another species, not included in the fluid description, also interacts with the scalar gradient. The fluid alone may then appear to lose entropy at a front, $C_j<0$, while the excess is transferred to the other component, so that the total entropy production remains non-negative.

\section{Results}
\label{sec:results}

In this section, we compare stationary profiles with and without particle number conservation.\footnote{The code that was used for numerical estimates of the steady-state solutions is available at \href{https://github.com/vasarm/ChemicalBubble.git}{https://github.com/vasarm/ChemicalBubble.git}.} We fix the temperature and chemical potential far ahead of the wall, $T_n$ and $\mu_n$ (identified with their values at nucleation), the phase transition strength $\alpha = \Delta V_0/\rho(T_n, \mu_n)$, where $\rho$ is the total energy density of the fluid including any radiation bath, and the wall velocity $v_w$.\footnote{The definition of $\alpha$ is the same as in Ref.~\cite{Krajewski:2024xuz}, while Ref.~\cite{Lewicki:2022nba} subtracts the thermal pressure, which gives $(\Delta V_0-p_n)/\rho_n=\alpha-1/3$ for a massless Boltzmann gas.} The remaining parameters are the mass $m$ of the particles inside the bubble and the size $g_*$ of the radiation bath. The species $\chi$ has a single degree of freedom, $g=1$. The wall velocity is treated as an input, so no closure condition is imposed here. In all scenarios the particles are massless outside the bubble ($m_+ = 0$) and massive inside ($m_- = m > 0$). Unless stated otherwise, the fluid consists of $\chi$ alone, $g_*=0$.

\subsection{Overview of the solutions}
\label{sec:overview}

\begin{figure}[t]
    \centering
    \includegraphics{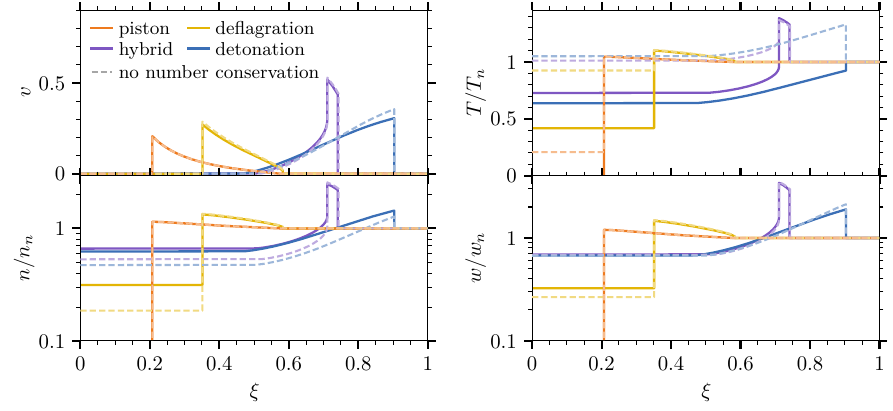}
    \caption{Profiles for a single species ($g_*=0$) with Boltzmann statistics. For each line we set parameters ($\alpha$, $m/T_n$, $v_w$): piston ($0.4$, $4.5$, $0.21$), deflagration ($0.4$, $3$, $0.35$), hybrid ($0.4$, $2$, $0.71$) and detonation ($0.4$, $2.5$, $0.9$). Solid lines: LTE with number conservation; dashed lines: without number conservation. The profiles use $\mu_n = 0$. Lines for the case without number conservation have the same values for ($\alpha$, $m/T_n$, $v_w$), but are in general not in LTE.}
    \label{fig:profiles}
\end{figure}

\begin{figure}[t]
    \centering
    \includegraphics{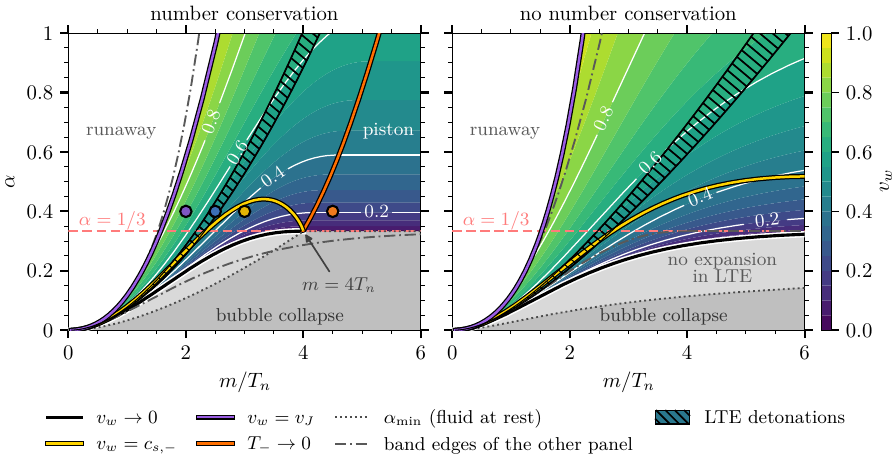}
    \caption{Wall velocity in local thermal equilibrium (LTE) for Boltzmann statistics with $g_*=0$ and $\mu_n=0$, with (left) and without (right) number conservation. The colour and the white contours give $v_w$ for deflagrations, hybrids and piston solutions. The yellow line, $v_w=c_{s,-}$, separates hybrids above it from deflagrations below it. To the right of the orange line, $T_-\to 0$, the wall acts as a piston. Other lines: limit $v_w\to 0$ (black), $\alpha_{\min}$ (dotted), $v_w=v_J$ (violet) and $\alpha=1/3$ (red dashed). Detonations satisfy LTE in the hatched band. The dash-dotted lines repeat the edges of the band of the other panel. The dots mark the profiles of Fig.~\ref{fig:profiles}.}
    \label{fig:lte_wall_velocity}
\end{figure}

The impact of number conservation on the fluid profiles is illustrated in Fig.~\ref{fig:profiles} for the four types of solutions at $\alpha=0.4$. From left to right these are a piston, a deflagration, a hybrid and a detonation, each for a different mass. For the deflagration and the hybrid the flow ahead of the wall is nearly the same in both cases. The differences can be observed inside the bubble, which is colder and denser with number conservation. Its temperature in the centre stays below $0.75\,T_n$, while in chemical equilibrium it remains within $10\%$ of $T_n$. The flow differs most for the detonation, where number conservation makes the fluid just behind the wall colder and slower. For the piston the bubble is empty, so that only the jump at the wall is shown. Without number conservation all profiles of the piston except the temperature are essentially the same due to the Boltzmann-suppressed interior $e^{-m/T_{-}}$. Below some temperature the interior no longer contributes to the matching conditions within numerical accuracy, so $T_{-}$ is not resolved.

The wall velocity is fixed by the entropy produced at the wall and it is largest in local thermal equilibrium (LTE), where the entropy flux is conserved across the wall, $\Delta s_w=0$ in Eq.~\eqref{eq:Delta_sz_front}. The dependence of the LTE wall velocity on the particle mass and on the transition strength is shown in Fig.~\ref{fig:lte_wall_velocity}, which anticipates several results of this section. The profiles of Fig.~\ref{fig:profiles} are LTE solutions with number conservation and are marked by dots. Stationary deflagrations and hybrids exist only in a band of transition strengths. They are separated by the yellow line, $v_w=c_{s,-}$, below which there are only deflagrations. Below the band no stationary solution is compatible with the second law and the bubble does not expand. Its lower edge is the limit $v_w\to 0$ (black line). It approaches $\alpha=1/3$ (red dashed line), at which $\Delta V_0=p_n$. Between the black and the dotted line stationary solutions exist, but the wall would destroy entropy. Below the dotted line, $\alpha_{\min}$ of Sec.~\ref{sec:existence}, no stationary solution exists and the bubble collapses even if LTE is not assumed. Above the band, which ends at the violet line, the LTE velocity exceeds the Jouguet velocity $v_J$ and the wall runs away unless out-of-equilibrium friction stops it.

For $m\gtrsim T_n$ number conservation narrows the band from both sides. The limit $v_w\to 0$ ends at $m=4T_n$, where the enthalpy per particle ahead of the wall, Eq.~\eqref{eq:bernoulli}, can no longer supply the rest mass. For $m>4T_n$ the dotted line follows $\alpha=1/3$. Heavier particles enter the bubble only behind fast walls in strong transitions. To the right of the orange line in Fig.~\ref{fig:lte_wall_velocity}, on which $T_-\to 0$, and for $\alpha>1/3$ they do not enter at all and the wall then acts as a piston that sweeps the plasma along with a velocity that depends only on $\alpha$, so that a stationary solution exists for every mass. For $\alpha<1/3$ the bubbles can collapse in both cases, but compared with chemical equilibrium, the number-conserving case has a sharp transition at $m = 4T_n$, so that all bubbles with $m > 4T_n$ and $\alpha < 1/3$ collapse. This will be discussed in more detail in Sec.~\ref{sec:existence}.

In a narrow range of $\alpha$ a detonation satisfies LTE for the same parameters as a deflagration or a hybrid, but with a higher velocity. These solutions are depicted by a black hatched region in Fig.~\ref{fig:lte_wall_velocity} (see also Figs.~\ref{fig:scan_entropy_production_nc} and~\ref{fig:scan_entropy_production_nnc}). The detonation of Fig.~\ref{fig:profiles} is an example. Hydrodynamical simulations that assume LTE find no stationary detonations. The wall either settles on the slower solution or accelerates past $v_J$ and runs away~\cite{Krajewski:2024gma}. Finally, the second law forbids the wall to destroy entropy, so that the LTE velocity is an upper bound for deflagrations and hybrids. Entropy production by out-of-equilibrium effects slows the wall down and can stop a runaway. This is discussed in detail in Sec.~\ref{sec:entropy_production}.

\subsection{Existence of stationary solutions}
\label{sec:existence}

\begin{figure}[t]
    \centering
    \includegraphics{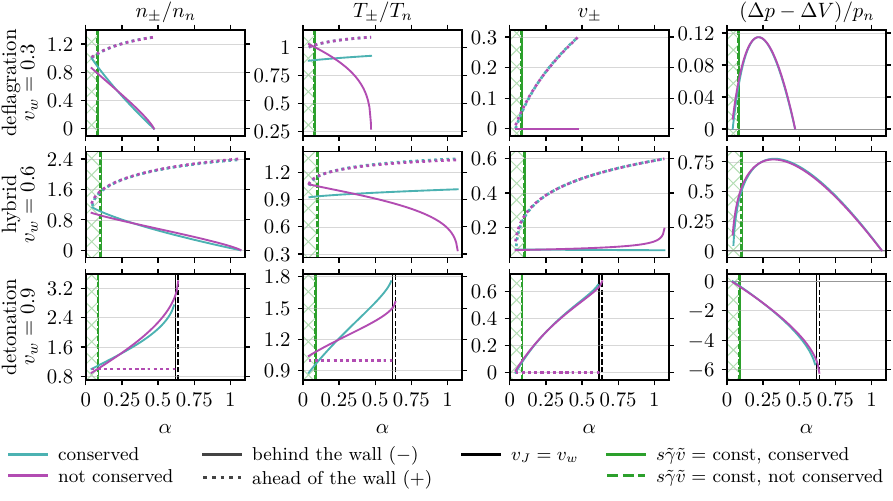}
    \caption{Quantities at the wall as functions of $\alpha$ for Boltzmann statistics with $m/T_n \approx 1.11$, $\mu_n=0$ and $g_*=0$, with (teal) and without (purple) number conservation, behind ($-$, solid) and ahead of ($+$, dotted) the wall. \emph{Columns:} $n_\pm/n_n$, $T_\pm/T_n$, the fluid velocities $v_\pm$ in the plasma frame and minus the driving pressure, $(\Delta p - \Delta V_0)/p_n$. \emph{Rows:} deflagrations ($v_w=0.3$), hybrids ($v_w=0.6$) and detonations ($v_w=0.9$). Vertical lines: $v_J=v_w$ (black) and LTE at the wall (green), solid with and dashed without number conservation. In the hatched region the wall destroys entropy.}
    \label{fig:parameter_scan_alpha}
\end{figure}

\begin{figure}[t]
    \centering
    \includegraphics{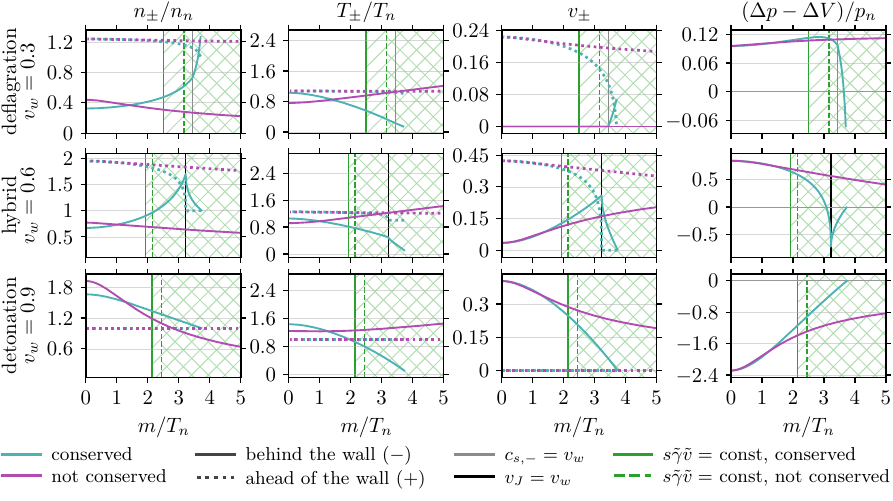}
    \caption{Quantities at the wall as functions of $m/T_n$ for Boltzmann statistics with $\alpha=0.3$, $\mu_n=0$ and $g_*=0$, with (teal) and without (purple) number conservation, behind ($-$, solid) and ahead of ($+$, dotted) the wall. \emph{Columns:} $n_\pm/n_n$, $T_\pm/T_n$, the fluid velocities $v_\pm$ in the plasma frame and minus the driving pressure, $(\Delta p - \Delta V_0)/p_n$. \emph{Rows:} $v_w=0.3$, $0.6$ and $0.9$. Vertical lines: $c_{s,-}=v_w$ (grey), $v_J=v_w$ (black) and LTE at the wall (green), solid with and dashed without number conservation. The hatched regions violate the second law at the wall.}
    \label{fig:parameter_scan_mass}
\end{figure}

The forces on the bubble wall can be divided into the driving force and the backreaction~\cite{Ai:2021kak}
\be
    \frac{F_{\text{drive}}}{A} =  \Delta V_0 - \Delta p\,,
    \qquad
    \frac{F_{\text{back}}}{A} = -\Delta\{(\tilde{\gamma}^2-1)w\}\,.
\ee
The former is the static pressure difference across the wall, including the potential difference $\Delta V_0$. The latter is caused by the fluid's response to the wall's motion. Here $\Delta X = X_+ - X_-$ denotes the jump across the wall, so that $\Delta p = p_{+} - p_{-}$. The vacuum energy difference $\Delta V_0$ pushes the wall outwards, while the fluid pressure difference $\Delta p$ opposes it whenever $p_+ > p_-$. The backreaction is minus the jump in the kinetic momentum flux through the wall. A stationary state requires the total force to vanish, $F_{\rm drive} + F_{\rm back} = 0$, which is the matching condition~\eqref{eq:matching_equation_2} rewritten with $\tilde\gamma^2\tilde v^2 = \tilde\gamma^2 - 1$. Combined with Eq.~\eqref{eq:matching_equation_1}, it gives
\be
    \Delta V_0 - \Delta p = w_+\tilde\gamma_+^2\tilde v_+\,(\tilde v_+ - \tilde v_-)\,.
\ee
For deflagrations, where $\tilde v_-=v_w$, and for the hybrids in Fig.~\ref{fig:parameter_scan_alpha} the fluid speeds up as it crosses the wall, $\tilde v_- > \tilde v_+$, so the driving pressure is negative, that is, the pressure of the fluid heated ahead of the wall exceeds $\Delta V_0$ and must be balanced by backreaction. For hybrids this is not general. Since $\tilde v_-=c_{s,-}$, the fluid slows down at the wall when $c_{s,-}<\tilde v_+$, which happens for the heaviest particles in Fig.~\ref{fig:parameter_scan_mass}. The heating of the fluid ahead of the wall is also the origin of the hydrodynamic obstruction~\cite{Konstandin:2010dm, Ai:2024shx}. For detonations, $\tilde v_- < \tilde v_+$ and the driving pressure is positive. At fixed wall velocity, stationary solutions exist only in a finite range $\alpha_{\min}\le\alpha\le\alpha_{\max}(v_w)$. For $\alpha<\alpha_{\min}$ the transition is too weak, and the vacuum energy is smaller than the pressure difference across the wall even when the fluid is at rest, see Eq.~\eqref{eq:matching_equation_2}. For $\alpha>\alpha_{\max}(v_w)$ no consistent flow profile exists for this wall velocity, and stationary solutions are found only for faster walls.

The dependence of the state at the wall on the transition strength is shown in Fig.~\ref{fig:parameter_scan_alpha} for three wall velocities, with and without number conservation. The slowest walls ($v_w=0.3$) are deflagrations, $v_w=0.6$ gives hybrids, and the fastest walls ($v_w=0.9$) are detonations. At this mass, $m/T_n \approx 1.11$, number conservation barely changes the driving pressure or the fluid ahead of the wall, but it does change the state behind it: for deflagrations and hybrids without number conservation the interior cools strongly as $\alpha$ grows, while with number conservation $T_-$ stays close to $T_n$. Number conservation matters much more for heavier particles, as shown below. Since $v_J$ is the lowest wall velocity for which a detonation exists, there are no detonations at $v_w = 0.9$ for $\alpha$ beyond the black vertical lines.

\paragraph{Lower bound on the transition strength.}
The lower bound $\alpha_{\min}$ is the same for all three wall velocities of Fig.~\ref{fig:parameter_scan_alpha}. There the flow vanishes, $v_\pm \to 0$, so $\tilde v_\pm \to v_w$ on both sides of the wall and the driving pressure $\Delta V_0 - \Delta p$ vanishes as well. The energy flux matching, Eq.~\eqref{eq:matching_equation_1}, then gives $w_- = w_+$ (and Eq.~\eqref{eq:matching_equation_3} gives $n_- = n_+$ with number conservation), so $\alpha_{\min}$ depends only on the fluid at rest and not on $v_w$. It does depend on whether the particle number is conserved, which sets the upper bound on the mass discussed below.

For a Boltzmann gas without a radiation bath, the lower bound can be given in closed form. In the limiting state the fluid is at rest in the plasma frame, $v_\pm=0$, so that Eqs.~\eqref{eq:matching_equation_1} and~\eqref{eq:matching_equation_2} give $w_-=w_n$ and $\Delta V_0=p_n-p_-$. With $w_n=4p_n$ and $\rho_n=3p_n$ this gives
\be\label{eq:alpha_min}
    \alpha_{\min}=\frac{1}{3}\left(1-\frac{4p_-}{w_-}\right)=\frac{1/3-\omega_-}{1+\omega_-}\,,
\ee
where $\omega_-\equiv\omega(m/T_-)$ is the barotropic index inside the bubble. This expression holds with and without number conservation. The two cases differ only in the condition that fixes the temperature $T_-$ inside the bubble,
\bea\label{eq:alpha_min_T}
    &m\,\frac{K_3(m/T_-)}{K_2(m/T_-)}=4\,T_n \qquad\qquad \mbox{$N$ conserved}\,,
    \\
    &m^3\,T_-\,K_3(m/T_-)=8\,T_n^4 \,\,\qquad \mbox{$N$ not conserved}\,.
\eea
With number conservation, the condition follows from Eq.~\eqref{eq:bernoulli}, $w_-/n_-=w_n/n_n$, and holds for any $\mu_n$. In this case $n_-=n_n$ by Eq.~\eqref{eq:matching_equation_3}, so that $p_-/p_n=T_-/T_n$ and $\alpha_{\min}=(1-T_-/T_n)/3$. Since $K_3>K_2$, the condition can be solved only for $m<4T_n$. For $m\ge 4T_n$ the limiting state with the fluid at rest does not exist, and the lower bound on $\alpha$ depends on $v_w$ and exceeds $1/3$. For a moving fluid, Eq.~\eqref{eq:bernoulli} with $w_+/n_+=4T_+$ and $w_-/n_->m$ gives the necessary condition $m<4T_+\tilde\gamma_+/\tilde\gamma_-$, which reduces to $m<4T_n$ when the fluid is at rest. Without number conservation, the condition follows from Eq.~\eqref{eq:matching_equation_1}, $w_-(T_-)=w_n$ at $\mu=0$. It has a solution for every $m$, and $m/T_-$ grows only logarithmically with $m/T_n$, so that $\alpha_{\min}$ approaches $1/3$ slowly. The lower bounds for the two cases are shown by the dotted lines in Fig.~\ref{fig:lte_wall_velocity}. With number conservation, stationary solutions for $m\ge 4T_n$ exist for all $\alpha>1/3$, since the wall can act as a piston, as we discuss below.

\paragraph{Upper bound on the transition strength.}
For deflagrations and hybrids, the upper bound is where the wall drags the fluid in front of it along, $v_+ \to v_w$. No fluid then flows through the wall, and by Eqs.~\eqref{eq:matching_equation_1} and~\eqref{eq:matching_equation_3} the enthalpy and number density inside go to zero. This is also why the two scenarios differ behind the wall. Without number conservation $\mu_- = 0$, so $w_-$ depends on $T_-$ alone, and $w_- \to 0$ forces $T_- \to 0$. With number conservation, the interior instead becomes dilute through a large negative $\mu_-$. The few particles that enter keep their energy, leaving a warm gas far from chemical equilibrium. When number-changing processes eventually restore chemical equilibrium after the transition, the relaxation of $\mu$ to zero at fixed energy density produces additional entropy.

In this limit the wall acts as a piston. Since $p_-\to 0$, Eq.~\eqref{eq:matching_equation_2} reduces to $p_+=\Delta V_0$, so that $\alpha_{\max}=p_+/(3p_n)$ depends only on $v_w$ and exceeds $1/3$. With number conservation, Eq.~\eqref{eq:bernoulli} allows particles to enter in this limit only for $m<4T_+$. For heavier particles the interior is empty, and the piston remains a stationary solution.

\paragraph{Upper bound on the mass.}
The dependence of the state at the wall on the particle mass, with all other parameters fixed, is shown in Fig.~\ref{fig:parameter_scan_mass} for $\alpha=0.3$. For small $m/T_n$ the solutions approach a plateau. Since a larger mass lowers both $c_{s,-}$ and $v_J$, increasing $m/T_n$ at fixed $v_w$ turns deflagrations into hybrids and hybrids into detonations. This happens at $v_w=0.3$ and at $v_w=0.6$, respectively, while the walls with $v_w=0.9$ are detonations throughout. For large $m/T_n$, more energy is needed to give the particles their rest mass at the wall, so less is converted into kinetic energy and the fluid ahead of the wall moves more slowly. The heavy particles also cool down after crossing the wall. With $\alpha=0.3$ and number conservation, stationary solutions exist when $m/T_n \lesssim 3.7$.

This bound reflects the energy budget of the particles. The energy available to each particle is the enthalpy per particle, Eq.~\eqref{eq:bernoulli}, which is $4T_n$ in the undisturbed plasma. Inside the bubble it must supply the rest mass and the thermal enthalpy, $m+5T_-/2$ for a non-relativistic gas. For the branches that reach the state with the fluid at rest, the upper bound is the mass at which the lower bound $\alpha_{\min}$, Eq.~\eqref{eq:alpha_min}, reaches the chosen value of $\alpha$. With number conservation, the pressure balance, Eq.~\eqref{eq:matching_equation_2}, together with the number balance, Eq.~\eqref{eq:matching_equation_3}, fixes the temperature inside the bubble to $T_-=(1-3\alpha)T_n$, so that the bound is $m/T_n\simeq 4+15(\alpha-1/3)/2$ for $\alpha$ close to $1/3$. Eq.~\eqref{eq:alpha_min_T} gives $m/T_n=3.745$ for $\alpha=0.3$, consistent with the numerical bound in Fig.~\ref{fig:parameter_scan_mass}. For heavier particles the enthalpy is insufficient, and no stationary solutions exist. The value $3.745$ applies to the detonations at $v_w=0.6$ and $0.9$. The hybrid at $v_w=0.3$ cannot reach the state with the fluid at rest, since $\tilde v_-=c_{s,-}<v_w$ implies $v_- > 0$. It ends slightly earlier, at $m/T_n=3.709$, where its shock front disappears. Near the upper bound the chemical potential inside the bubble exceeds the mass, $\mu_->m$. The Boltzmann approximation fails there, and the position of the bound depends on the statistics (see Sec.~\ref{sec:entropy_production}).

We stress that this bound exists only for $\alpha<1/3$. For $\alpha>1/3$ a stationary solution exists for every mass. However, particles can enter the bubble only up to a certain mass that depends on $v_w$. When they are too heavy to enter, the wall acts as a piston with $\alpha=\alpha_{\max}(v_w)$. This fixes its velocity in terms of $\alpha$ alone, e.g.\ $v_w=0.21$, $0.33$ and $0.58$ for $\alpha=0.4$, $0.5$ and $1$. In LTE this is the case to the right of the orange line in Fig.~\ref{fig:lte_wall_velocity}, on which $m=4T_+$.

The piston is the hydrodynamic counterpart of the reflection of heavy particles by the wall. In a kinetic description a particle crosses the wall only if its momentum normal to the wall, measured in the wall frame, exceeds the mass that it acquires~\cite{Baker:2019ndr, Chway:2019kft}. The corresponding condition for the fluid is the bound $m<4T_+\tilde\gamma_+/\tilde\gamma_-$ derived above, in which the enthalpy per particle in the wall frame replaces the momentum of a single particle. In both descriptions fast walls, $\tilde\gamma_+\gg 1$, let heavier particles pass. The two descriptions differ for slow walls. The kinetic description keeps the Boltzmann-suppressed tail of particles that are energetic enough to cross, which sets the filtered abundance~\cite{Baker:2019ndr, Chway:2019kft}. A stationary flow that is in LTE on both sides of the wall cannot carry this tail, because Eq.~\eqref{eq:bernoulli} fixes the energy transported per particle. The flow through the wall then vanishes. The leakage of energetic particles is a correction beyond LTE that our description does not capture.

The second law restricts the mass range further. Only the solutions to the left of the green lines in Fig.~\ref{fig:parameter_scan_mass} are compatible with the second law at the wall, Eq.~\eqref{eq:Delta_sz_front}. For the parameters of this figure and with number conservation, this restricts the physical range to $m/T_n \lesssim 2$--$2.5$, well below the bound $m/T_n\lesssim 3.7$. In general the limit is the mass at which $v_w$ equals the LTE wall velocity of Fig.~\ref{fig:lte_wall_velocity}. For a given $\alpha<1/3$ it is largest for the slowest walls, where it reaches the black line of that figure, e.g.\ $m/T_n\simeq 3.0$ for $\alpha=0.3$ (see also Sec.~\ref{sec:entropy_production}).

Without number conservation an upper bound on the mass also exists for $\alpha < 1/3$. As in the number-conserving case, it is the mass at which $\alpha_{\min}$ (dotted line in the right panel of Fig.~\ref{fig:lte_wall_velocity}) reaches $\alpha$, but it is many orders of magnitude higher. For instance, $m/T_n \approx 7\times 10^4$ for $\alpha = 0.3$. The difference arises because the number of heavy particles inside the bubble is now Boltzmann suppressed and thus a smaller energy budget is needed. Unlike in the number-conserving scenario, the gas inside heats up, since the released energy goes into the few remaining particles. Near this bound $m/T_-\simeq 37$ and $T_-\simeq 1.9\times 10^{3}\,T_n$, so that the interior is a dilute gas of very hot and very heavy particles. With $w_-=w_n$ the pressure balance requires $p_-/w_-=(1-3\alpha)/4$. For a heavy gas $p_-/w_- \simeq T_-/m$, and $m/T_-$ grows only logarithmically with $m/T_n$, so that the bound is finite for any $\alpha < 1/3$ and diverges as $\alpha \to 1/3$. For $\alpha \geq 1/3$ the vacuum energy is at least as large as the thermal pressure ahead of the wall, $\Delta V_0 \geq p_n$, so that the fluid behind the wall cannot come to rest and the detonations continue to arbitrarily large $m/T_n$.

\subsection{Entropy production}
\label{sec:entropy_production}

\begin{figure}[p]
    \centering
    \includegraphics[width=0.95\linewidth]{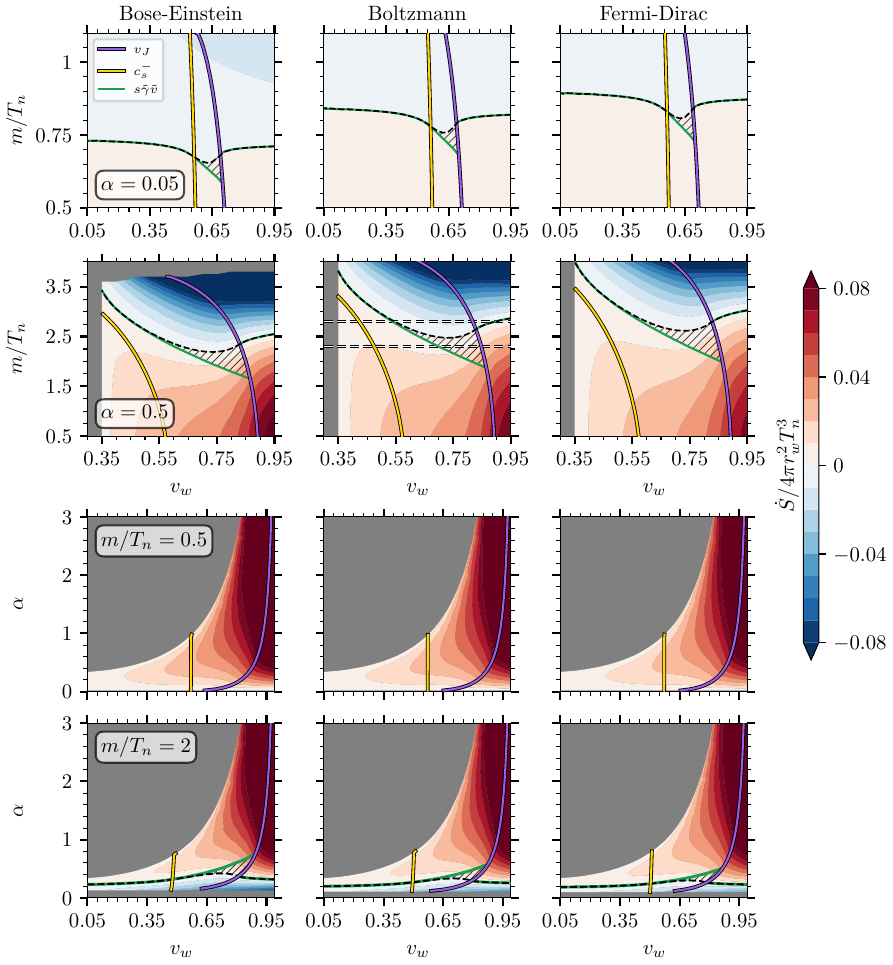}
    \caption{Entropy production per unit area of the bubble wall, Eq.~\eqref{eq:Sdot_C}, with number conservation. \emph{Rows:} $\alpha=0.05$, $\alpha=0.5$, $m/T_n=0.5$ and $m/T_n=2$. \emph{Columns:} Bose--Einstein, Boltzmann and Fermi--Dirac statistics. Lines: $v_w=c_{s,-}$ (yellow), $v_w=v_J$ (violet), $\dot S=0$ (black dashed) and LTE at the wall, $C_w=0$ (green). Blue regions have $\dot S<0$. In the hatched region the wall destroys entropy while $\dot S>0$. No solutions were found in the dark grey region. Its boundary is the piston solution, $\alpha=\alpha_{\max}(v_w)$, except at the top of the Bose--Einstein panel for $\alpha=0.5$. The white dashed lines mark the cuts of Fig.~\ref{fig:entropy-per-particle-ratios}.
    }
    \label{fig:scan_entropy_production_nc}
\end{figure}
\afterpage{\clearpage}

\begin{figure}[p]
    \centering
    \includegraphics[width=0.95\linewidth]{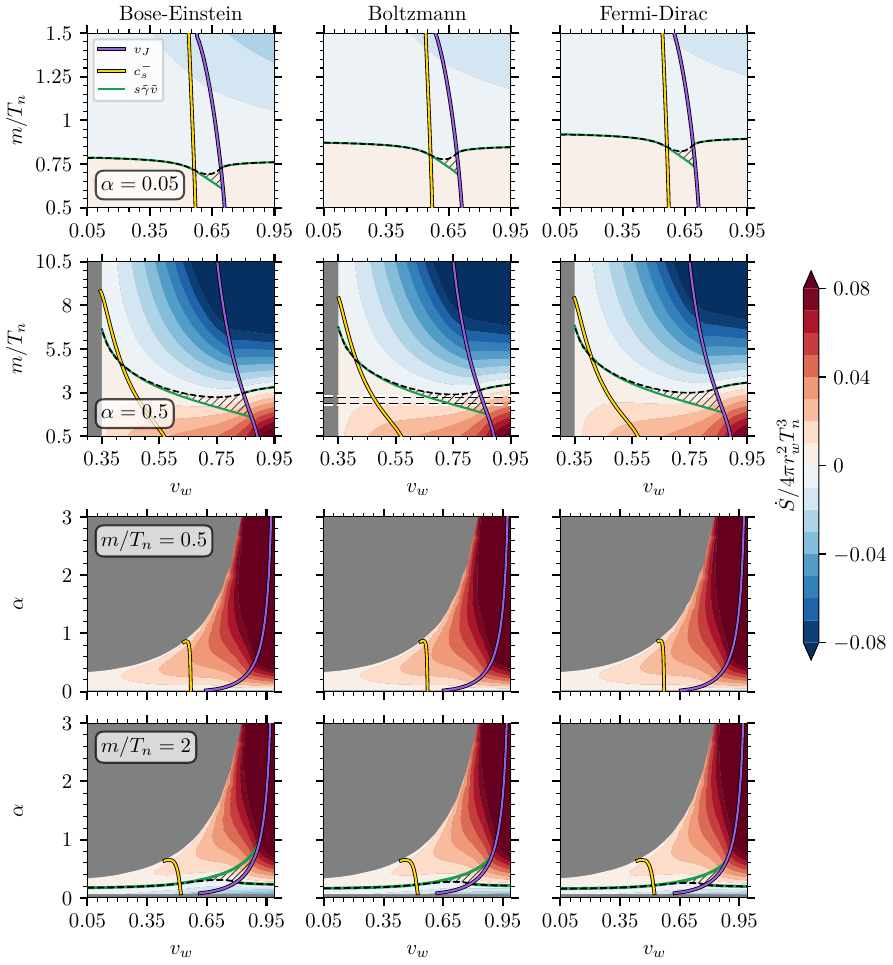}
    \caption{Same as Fig.~\ref{fig:scan_entropy_production_nc}, but without particle number conservation $\partial_\mu n^\mu \neq 0$.}
    \label{fig:scan_entropy_production_nnc}
\end{figure}

The matching conditions leave one condition open, which in a full treatment fixes the wall velocity. A common closure is to prescribe the entropy production at the wall, most often to require that the entropy flux $s\tilde\gamma\tilde v$ is continuous across the wall, $C_w=0$ in Eq.~\eqref{eq:C_f}. This is the local thermal equilibrium (LTE) limit~\cite{BarrosoMancha:2020fay, Balaji:2020yrx, Ai:2021kak, Ai:2023see}. Out-of-equilibrium effects at the wall, such as friction from $\delta f$~\cite{Branchina:2025adj} or scalar field fluctuations~\cite{Eriksson:2025owh}, produce additional entropy (see Appendix~\ref{app:entropy}). Here $v_w$ remains an input, and we instead map the entropy production of the whole system, $\dot S$ of Eq.~\eqref{eq:Sdot_C}, over the $(v_w, m/T_n)$ and $(v_w,\alpha)$ planes. In these maps the yellow line, $v_w=c_{s,-}$, separates deflagrations from hybrids. The violet line marks the Jouguet velocity, $v_w = v_J$, at which $\tilde{v}_{-} = c_{s,-}$ with undisturbed plasma ahead of the wall. It ends where $v_J = c_{s,+}$, since detonations require $\tilde v_+ = v_w > c_{s,+}$.

\begin{figure}[!t]
    \centering
    \includegraphics[width=1\linewidth]{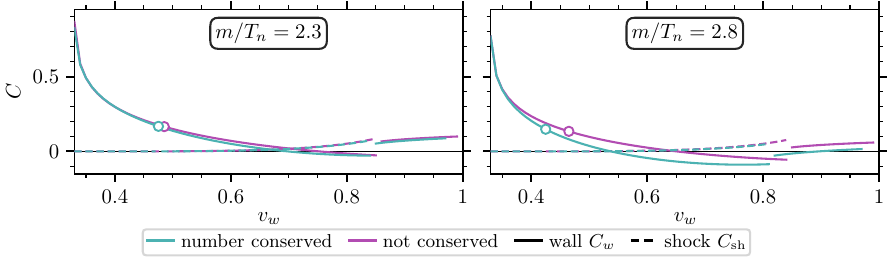}
    \caption{Entropy-flux jumps $C_j$ for Boltzmann statistics, Eq.~\eqref{eq:C_f}, at the wall ($C_w$, solid) and at the shock ($C_{\rm sh}$, dashed) along the white dashed lines in the Boltzmann panels of Figs.~\ref{fig:scan_entropy_production_nc} and~\ref{fig:scan_entropy_production_nnc} (\emph{left:} $m/T_n=2.3$; \emph{right:} $m/T_n=2.8$), both for $\alpha=0.5$. The case with number conservation is shown by teal lines and the one without number conservation by purple lines. With number conservation $C_j$ is the jump in $\ln(s/n)$. Entropy is produced when $C_j>0$. The circles mark the change from deflagration to hybrid. The change from hybrid to detonation appears as a discontinuity.}
    \label{fig:entropy-per-particle-ratios}
\end{figure}

As discussed in Sec.~\ref{sec:entropy}, the second law requires $C_j\ge0$ at every front separately, and $\dot S\ge0$ is only a necessary condition. The shock always produces entropy regardless of the statistics used (Appendix~\ref{app:entropy}, see also $C_{\rm sh}$ in Fig.~\ref{fig:entropy-per-particle-ratios}), so the binding constraint is $C_w\ge0$.
The LTE line $C_w=0$ (green in Figs.~\ref{fig:scan_entropy_production_nc}--\ref{fig:scan_entropy_production_nnc}) therefore bounds the physical region. For Boltzmann statistics it is a cut through the LTE wall velocity of Fig.~\ref{fig:lte_wall_velocity} at fixed $\alpha$ or $m/T_n$. Solutions on the side where the wall destroys entropy are excluded, at larger $m/T_n$ in the upper two rows and at smaller $\alpha$ in the fourth row of Figs.~\ref{fig:scan_entropy_production_nc} and~\ref{fig:scan_entropy_production_nnc}. This includes the solutions between the LTE line and the $\dot S=0$ line, where $\dot S>0$ only because the shock outweighs the entropy destroyed at the wall. This exclusion assumes that the fluid is the only carrier of entropy at the wall, see the end of Sec.~\ref{sec:entropy}.

Overall, entropy production grows with the wall velocity and is largest for detonations (Figs.~\ref{fig:scan_entropy_production_nc} and~\ref{fig:scan_entropy_production_nnc}), but not monotonically: for weak transitions the $\dot S=0$ line dips near the hybrids, so at fixed $m/T_n$ the sign of $\dot S$ can change twice with $v_w$. For deflagrations the LTE line lies on top of the $\dot S=0$ line, so the shock contributes little to $\dot S$, and for detonations, which have no shock, the two lines coincide exactly. They separate only for faster hybrids, where the shock is strong enough to compensate for the entropy destroyed at the wall, see Fig.~\ref{fig:entropy-per-particle-ratios}.
 
The physical region is larger without number conservation and, among the statistics, largest for Fermi--Dirac and smallest for Bose--Einstein. Both trends follow from the energy budget per particle discussed in Sec.~\ref{sec:existence}. Without number conservation the heavy particles inside the bubble are Boltzmann-suppressed, so not every particle has to be given the mass $m$. For the different statistics, the mean energy of a massless particle at $\mu=0$ is $\rho/n \approx 2.70\,T$ for Bose--Einstein, $3\,T$ for Boltzmann and $3.15\,T$ for Fermi--Dirac statistics. The quantity that enters the matching through Eq.~\eqref{eq:bernoulli} is the enthalpy per particle, $w/n=4\rho/(3n)\approx 3.60\,T$, $4\,T$ and $4.20\,T$, respectively.
The state with the fluid at rest, which sets $\alpha_{\min}$, requires $w_-/n_-=w_n/n_n$ and $n_-=n_n$ for any statistics, see Eqs.~\eqref{eq:bernoulli} and~\eqref{eq:matching_equation_3}. For $g_*=0$ and $\mu_n=0$ it exists for $m<4\,T_n$ for the Boltzmann gas. For bosons it ends at $m=3.27\,T_n$, where $\mu_-$ reaches $m$. For fermions it ends at $m=3.82\,T_n$, where the gas inside the bubble becomes completely degenerate, $T_-\to 0$. These end points lie in the region excluded by the second law. For the physical solutions the second law implies $\mu<m$ inside the bubble (Sec.~\ref{sec:composition}), so that a condensate does not form.

The dependence of the entropy production on $\alpha$ at fixed $m/T_n$ is shown in the lower two rows of Figs.~\ref{fig:scan_entropy_production_nc} and~\ref{fig:scan_entropy_production_nnc}. For $m/T_n=2$ the LTE line excludes weak transitions, where the released vacuum energy does not cover the mass the particles gain, and it rises across the hybrids, where the shock contribution is largest.

Number conservation generally lowers the entropy production for the same parameters. The LTE condition at the wall does not uniquely fix the solution: at fixed $m/T_n$ it can be satisfied both by a hybrid and by a detonation (hatched band in Fig.~\ref{fig:lte_wall_velocity}). Moreover, $C_w$ is discontinuous at the Jouguet velocity, so its sign can change between the hybrid and the detonation branch without passing through LTE. This is why the hatched region in Fig.~\ref{fig:scan_entropy_production_nc} ends at the violet line. To resolve this, hydrodynamical simulations are required. When LTE is assumed inside the wall, deflagrations and hybrids are preferred. When an effective entropy production is included, detonations become viable stationary states and are then usually preferred~\cite{Krajewski:2024zxg}.

The contributions of the bubble wall and of the shock front to the entropy production are shown separately in Fig.~\ref{fig:entropy-per-particle-ratios}. For the slowest walls $\dot S \to 0$. There the upper bound $\alpha_{\max}(v_w)$ for deflagrations (Sec.~\ref{sec:existence}) falls towards the fixed $\alpha=0.5$, the wall drags the fluid ahead of it along, $\tilde v_+\to0$, and the entropy flux through the wall vanishes, so the prefactor $(s\tilde\gamma\tilde v)_{w,+}$ in Eq.~\eqref{eq:Sdot_C} suppresses $\dot S$. Without number conservation, $C_w$ is slightly larger, so the wall increases the entropy flux by a larger fraction. By the second law (Sec.~\ref{sec:entropy}), any closure that fixes the entropy production at the wall must satisfy $C_w\ge0$.

We find that the matching conditions also admit inverse and mixed profiles, in which part of the fluid flows towards the centre of the bubble~\cite{Barni:2026ecg, Barni:2026cxi}. In our model inverse profiles appear above the upper bound on the mass of Sec.~\ref{sec:existence}, i.e.\ the mass at which $\alpha_{\min}(m/T_n)$ reaches the chosen value of $\alpha$ (e.g.\ $m/T_n=1.27$ with and $1.59$ without number conservation for $\alpha=0.05$). Mixed profiles also appear close to this bound. All inverse and mixed solutions we found decrease the entropy flux across the wall, $(s\tilde\gamma\tilde v)_-<(s\tilde\gamma\tilde v)_+$, independently of statistics, and are thus excluded by the second law, Eq.~\eqref{eq:Delta_sz_front}.

\subsection{Efficiency factor for gravitational waves}

The GW signal from sound waves is set by the kinetic energy of the bulk fluid motion that the expanding bubble induces. We quantify it by the kinetic energy fraction~\cite{Giese:2020rtr,Giese:2020znk}
\be
    K = \frac{\rho_{\rm fl}}{\rho_n + \Delta V_0} = \frac{\kappa\alpha}{1+\alpha}\,, \qquad
    \mbox{where} \qquad
    \rho_{\rm fl} = \frac{3}{v_w^3}\int_0^{1} w\,\gamma^2 v^2\,\xi^2\,\mathrm{d}\xi\,.
\ee
Here $\rho_n + \Delta V_0$ denotes the total energy density of the symmetric phase ahead of the wall, and $\kappa = \rho_{\rm fl}/\Delta V_0$ is the efficiency factor. It gives the fraction of vacuum energy that is converted into bulk motion~\cite{Kamionkowski:1993fg,Espinosa:2010hh}. Numerical simulations show that the sound-wave contribution to GWs induced by phase transitions scales as $\Omega_{\rm GW} \propto K^2$~\cite{Hindmarsh:2015qta,Hindmarsh:2017gnf,Hindmarsh:2019phv,Caprini:2019egz}. For strong transitions, $\alpha \gtrsim 0.1$, simulations find a weaker scaling with $K$~\cite{Cutting:2019zws}.

\begin{figure}
    \centering
    \includegraphics[width=1\linewidth]{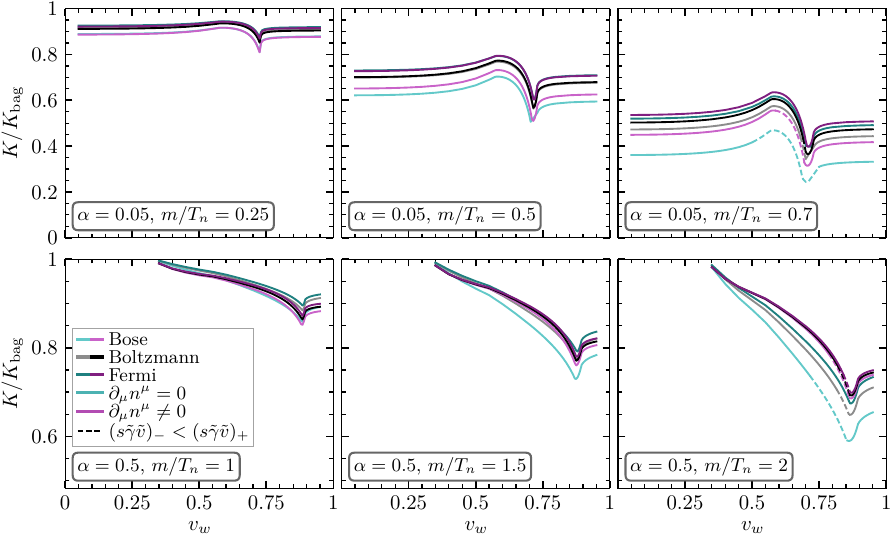}
    \caption{Kinetic energy fraction $K$ relative to the bag model with $c_{s,+}^2 = c_{s,-}^2 = 1/3$, at the same
    $\alpha$ and $v_w$, for weak ($\alpha = 0.05$, top) and strong ($\alpha = 0.5$, bottom) transitions. Teal curves show results with particle number conservation, purple curves those without it. Dashed lines show solutions for which the second law is violated at the wall, $(s\tilde\gamma\tilde v)_- < (s\tilde\gamma\tilde v)_+$. Lighter shades are Bose--Einstein, darker shades Fermi--Dirac. For Boltzmann fluid, the grey lines correspond to number conservation and black without it.}
    \label{fig:Efficiency_factor}
\end{figure}

The kinetic energy fraction is compared with that of the bag model, $c_{s,+}^2 = c_{s,-}^2 = 1/3$, in Fig.~\ref{fig:Efficiency_factor}.\footnote{In the bag model, the speed of sound is constant, $c_s^2 = 1/3$, so the velocity and enthalpy profiles, and with them $K$, are the same with and without number conservation~\cite{Bea:2024bxu}. Only the number density and the temperature differ.}  In all cases shown the fluid carries less kinetic energy than in the bag model, about $10\%$ less already at $m/T_n=0.25$ and more for heavier particles. There are two reasons for this. First, part of $\Delta V_0$ is spent on giving the particles their mass. Second, the massive plasma behind the wall has a smaller speed of sound, $c_{s,-}^2<1/3$, which lowers the Jouguet velocity. In both models $K$ is largest inside the hybrid range and drops steeply as $v_w$ approaches $v_J$, so the drop sets in at smaller $v_w$ for the massive plasma, and the suppression is strongest near its Jouguet velocity. For $\alpha=0.5$ the energy spent on the mass is a small fraction of $\Delta V_0$, and $K/K_{\rm bag}\simeq 1$ for the slowest walls. The ratio then decreases steadily with $v_w$ down to its minimum at $v_J$, as the smaller speed of sound behind the wall affects a growing part of the flow.

Bose--Einstein statistics gives the smallest kinetic energy fraction and Fermi--Dirac the largest. At the same temperature the Bose distribution has more particles at small momenta, $k\lesssim m$, where the mass matters, so a larger part of $\Delta V_0$ goes into the rest mass and $c_{s,-}$ is lower. Pauli blocking has the opposite effect for fermions. The differences are largest with number conservation, since the particles cannot disappear when they become heavy inside the bubble, so the rest-mass cost cannot be avoided. 

Otherwise, compared with the case without number conservation, number conservation has little effect: for Boltzmann and Fermi--Dirac statistics it changes $K$ by less than $3\%$, in either direction, except for the heaviest particles. For $m/T_n\simeq 0.7$ and $\alpha=0.05$, $K$ is reduced by up to $8\%\ (10\%)$ for Boltzmann and up to $5\%$ for Fermi--Dirac statistics. The percentages in brackets include the points that violate the second law of thermodynamics. A similar tendency is seen for $m/T_n\simeq 2$ and $\alpha=0.5$, where number conservation reduces $K$ by up to $5\%$ in both cases for Fermi--Dirac statistics and up to $7.5\%$ for Boltzmann. For bosons the reduction is $4$--$8\%$ at $m/T_n=0.5$ for $\alpha=0.05$ and reaches $21\%\ (28\%)$ for the heavier benchmark. For $\alpha=0.5$ the reduction vanishes or turns into a slight increase below $0.5\%$ for the slowest walls. For $m/T_n = 1.5$ the reduction reaches $\sim 5\%$ and for the heavier benchmark up to $14\%\ (16\%)$. It grows with $v_w$ up to its maximum near $v_J$.

\subsection{Effect of a radiation bath}
\label{sec:heat_bath}

We now couple the species $\chi$, whose mass changes across the bubble wall, to a radiation bath that carries the remaining $g_*$ degrees of freedom, as described in Sec.~\ref{sec:composition}. Only $\chi$ therefore exerts a direct pressure on the wall and number conservation is imposed on $\chi$ alone. Effectively, $\chi$ acts as a mediator that transfers energy from the phase transition to the rest of the plasma.

\begin{figure}[t]
    \centering
    \includegraphics{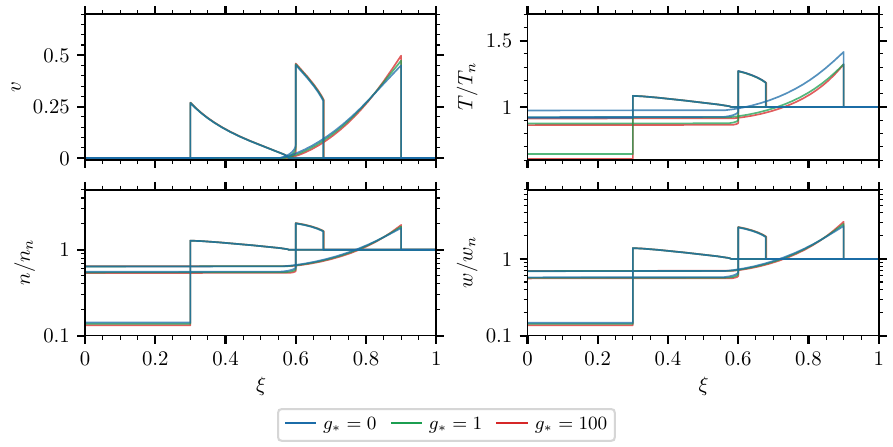}
    \caption{Effect of the size $g_*$ of the radiation bath on the profiles of Boltzmann fluids, with number conservation. The lower-left panel shows the number density of $\chi$, the species whose mass depends on the scalar field. Each panel shows a deflagration ($v_w=0.3$), a hybrid ($v_w=0.6$) and a detonation ($v_w=0.9$). Other parameters: $m/T_n \approx 1.11$, $\alpha=0.4$, $\mu_n = 0$.}
    \label{fig:g_profiles}
\end{figure}

The velocity, number density and enthalpy profiles depend only weakly on the size of the radiation bath, as illustrated in Fig.~\ref{fig:g_profiles} for number-conserving profiles with $g_*=0$, $1$ and $100$. The profiles for $g_*=1$ are already close to those for $g_*=100$. A massless Boltzmann species at $\mu=0$ contributes less to the total energy density than a single radiation degree of freedom, so already for $g_*=1$ the bath carries slightly more than half of the energy in the symmetric phase. The share of the massive $\chi$ inside the bubble is further reduced by Boltzmann suppression. Although $p_R/p_\chi$ is still only of order one for $g_*=1$, this is enough to bring the profiles close to the bath-dominated limit. In that limit, $p_R \gg p_\chi$ on both sides of the wall, Eq.~\eqref{eq:cs2_bath} gives $c_s^2 \to 1/3$ in both phases, and the fluid behaves as in the bag model, with $\chi$ contributing only a small correction to the equation of state. For a constant speed of sound the number density decouples from the flow~\cite{Bea:2024bxu}, so in this limit number conservation is expected to leave the velocity, temperature and enthalpy profiles unchanged.

The remaining differences, mostly between $g_*=0$ and $g_*\ge 1$, are inside the bubble and are most visible in the temperature: for the deflagration, the interior temperature drops to about $0.65\,T_n$ for $g_*=1$ and to about $0.6\,T_n$ for $g_*=100$, compared with about $0.9\,T_n$ for $g_*=0$, while the number density and enthalpy there are nearly unchanged. Outside, all species are massless for every $g_*$, so the plasma there is conformal with $c_s^2 = 1/3$. Inside, a larger $\chi$ energy fraction lowers the speed of sound $c_{s,-}$, which moves the inner end of the rarefaction wave to smaller $\xi$ and lengthens its tail.

\FloatBarrier
\section[Discussion and conclusions]{Discussion and conclusions}
\label{sec:concl}

We studied the stationary expansion of vacuum bubbles in a plasma whose particle number is conserved during the phase transition.\footnote{The code used is for numerical estimates is available at \href{https://github.com/vasarm/ChemicalBubble.git}{https://github.com/vasarm/ChemicalBubble.git}.} Number conservation adds a continuity equation to the fluid equations and a matching condition at each discontinuity. The speed of sound then depends on the temperature and on the chemical potential, which couples the number density to the flow. The entropy per particle, $s/n$, is, however, constant in the smooth parts of the flow. This fixes the chemical potential as a function of the temperature and effectively reduces the fluid equations to those of a barotropic fluid with a modified speed of sound. 

The main consequence of number conservation is a bound on the mass that the particles can acquire inside the true vacuum. The matching conditions imply the relativistic Bernoulli equation~\eqref{eq:bernoulli}, so the enthalpy per particle ahead of the wall must supply the rest mass and the thermal enthalpy of the particles inside the bubble. In the undisturbed plasma it is $4T_n$ for Boltzmann statistics. The state with the fluid at rest, which sets the lower bound $\alpha_{\min}$ on the transition strength, then exists only for $m<4T_n$ as shown in Fig.~\ref{fig:lte_wall_velocity}.  In chemical equilibrium the heavy particles inside the bubble are Boltzmann suppressed. A maximal mass then exists only for $\alpha<1/3$ and grows without limit as $\alpha\to 1/3$, while for $\alpha\geq 1/3$ stationary solutions exist for arbitrarily heavy particles. With number conservation particles that are too heavy cannot enter the bubble. For $\alpha>1/3$ a stationary solution nevertheless exists for every mass. The wall can then act as a piston that sweeps the plasma along with a velocity that depends on $\alpha$ and is independent of $m/T_n$. For $\alpha<1/3$ the bubble cannot expand. For $m\sim T_n$, number conservation hardly changes the fluid ahead of the wall and mainly affects the state inside the bubble. Its effect is suppressed when a radiation bath dominates the plasma, since the speed of sound then approaches $1/\sqrt{3}$ in both phases and the number density decouples from the flow.

The second main result concerns entropy production. In a stationary state the total entropy production per unit area of the wall is constant. It consists of the contributions of the shock front, which is always positive, and of the bubble wall. Since the second law of thermodynamics holds locally, the contribution of the wall must be non-negative as well. This excludes a range of wall velocities for which stationary solutions exist. The boundary of the excluded range is given by the solutions for which LTE is maintained across the wall (Fig.~\ref{fig:lte_wall_velocity}). In all cases we studied, the requirement that entropy is not destroyed at the wall is stronger than the bound from the existence of stationary solutions, which for $\alpha<1/3$ requires $m\lesssim 4T_n$ for all three statistics. Finally, for $\mu_n=0$ the second law also keeps $\mu<m$ inside the bubble, which rules out a Bose--Einstein condensate or a strongly degenerate Fermi gas.

The kinetic energy fraction is suppressed with respect to the bag model at the same $\alpha$ and $v_w$, both with and without number conservation. The amplitude of the GW signal from sound waves is therefore expected to be suppressed as well. The suppression arises because part of the vacuum energy is spent on the mass of the particles and because the lower speed of sound inside the bubble lowers the Jouguet velocity. Compared with chemical equilibrium, number conservation reduces the kinetic energy fraction for the heavier particles, by up to about $10\%$ for Boltzmann, $5\%$ for Fermi--Dirac and $20\%$ for Bose--Einstein statistics. For the lightest particles considered the change is below $3\%$ and can have either sign.

Our results suggest several directions for future work. We focused on direct profiles. The inverse and mixed profiles~\cite{Barni:2026cxi} that we found are all excluded by the second law (Sec.~\ref{sec:entropy_production}). Such profiles become important for a strong hierarchy of the speeds of sound, which is natural in dense matter~\cite{Barni:2026ecg}. Number-changing interactions can be included through a source term in the continuity equation. This introduces a time scale and self-similar stationary solutions no longer exist. Small bubbles are then expected to follow the number-conserving profiles, while large bubbles approach chemical equilibrium away from the wall. Following this evolution requires time-dependent simulations, which would also show whether the stationary solutions are reached dynamically~\cite{Krajewski:2023clt, Krajewski:2024gma, Krajewski:2024zxg}. With a conserved particle number the fluid behind a wall at terminal velocity is barotropic, so that such simulations and the sound-shell model~\cite{Hindmarsh:2019phv} can use the modified speed of sound as long as shocks are weak.

Particles heavier than the mass bound cannot enter the bubble, so that they accumulate in the false vacuum. For $\alpha>1/3$ the wall sweeps them along as a piston. This is the hydrodynamic counterpart of the reflection of heavy particles by the wall, which underlies the filtering and trapping scenarios for dark matter and primordial black holes~\cite{Baker:2019ndr, Chway:2019kft, Hong:2020est, Kawana:2021tde, Wada:2026iux}. Their fate is decided in the shrinking pockets of false vacuum~\cite{Lewicki:2023mik}, where the Bernoulli equation still holds but the plasma ahead of the wall is compressed and heated. With the source term above, the continuity equation becomes the rate equation for the dark matter abundance. Solving it along the fluid profiles would give the relic abundance of particles that annihilate while the bubbles expand, including the heating of the plasma ahead of the wall~\cite{Li:2026qvn, Wada:2026iux}. An extension to a conserved charge with $\mu_n\neq 0$ might have applications in the study of neutron stars and their mergers~\cite{Bea:2024bxu}.

\begin{acknowledgments}
We thank Ville Vaskonen for useful comments. This work was supported by the Estonian Research Council grants PSG869, TARISTU24-TK3, the Center of Excellence program TK202 and the Research Council of Finland grant 371542.
\end{acknowledgments}

\appendix

\section{Dissipative hydrodynamics}
\label{app:dissipative}

This appendix collects the background of Sec.~\ref{sec:theory}. Appendix~\ref{app:fluid_equations} summarises the decomposition~\eqref{eq:fluid_Landau} of the particle flux and of the energy-momentum tensor into equilibrium and dissipative parts and gives the equations of motion of the dissipative fluid. Appendix~\ref{app:entropy} derives the entropy balance at the fronts and the total entropy production quoted in Sec.~\ref{sec:entropy}.

\subsection{Equations of motion}
\label{app:fluid_equations}

The distribution function $f(t, \vec x, \vec k)$ of the plasma particles obeys the relativistic Boltzmann equation~\cite{cercignani2002relativistic}
\be
    k^\mu\partial_\mu f_i + m_i \partial_{k^\mu} (F_i^\mu f_i) 
    = -\mathcal{C}_i[f_j]\,,
\ee
where $F^\mu$ is a 4-force, and $\mathcal{C}[f]$ is a collision integral. The particles can be described by macroscopic quantities derived from the distribution function $f$. The first two moments are known as the particle flux 4-vector $n^\mu$ and the energy-momentum tensor $T^{\mu\nu}$ 
\bea
    n^{\mu} 
    &= \int \frac{\td^3 k}{(2\pi)^3 E}k^\mu f\,,
    \qquad
    T_{\rm f}^{\mu\nu} 
    &= \int \frac{\td^3 k}{(2\pi)^3 E}k^\mu k^\nu f\,.
\eea

We split the distribution function into an equilibrium part $f_{\rm eq}$ and a dissipative part $\delta f$. Here $f_{\rm eq}$ defines the local temperature $T$, chemical potential $\mu$ and 4-velocity $u^\mu$. The part $\delta f$ is then the departure from local thermal equilibrium (LTE), which gives rise to the dissipative terms below. If the collisions are fast compared with the other scales, we can use the Chapman--Enskog expansion~\cite{cercignani2002relativistic, DeGroot:1980dk, chapman1990mathematical}
\be
    f = f_{\rm eq} + \delta f\,, \qquad \delta f = \epsilon f^{(1)} + \epsilon^2 f^{(2)} + \dots\,,
\ee
where $\epsilon$ is a small parameter introduced for bookkeeping.

Decomposing with respect to $u^\mu$, the first two moments are given exactly as~\cite{DeGroot:1980dk, Csernai:1994xw, Muronga:2003ta}  
\begin{subequations}\label{eq:fluid_general}
\begin{align}
    & n^\mu = n u^\mu + \nu^\mu \,, \\
    & T_{\rm f}^{\mu\nu} = \rho u^\mu u^\nu - (p+\Pi)\Delta^{\mu\nu} + (q^\mu u^\nu + q^\nu u^\mu) + \pi^{\mu\nu}\, . 
\end{align}
\end{subequations}
Here $\rho$ is the energy density in the local rest frame, $p$ is the pressure, $n$ is the particle number density, and $\Pi$ is the bulk viscous pressure. The 4-velocity $u^\mu$ satisfies $u^\mu u_\mu = 1$ and $\nu^\mu$ describes the particle diffusion current. The tensor $\pi^{\mu\nu}$ describes shear stress, $\Delta^{\mu\nu} = g^{\mu\nu}-u^\mu u^\nu$ is the spatial projection operator, and $(q^\mu u^\nu + q^\nu u^\mu)$ describes the heat flux. All dissipative parts satisfy orthogonality relations:
\be
    u_\mu \nu^\mu =0\,, \quad 
    u_\mu \Pi \Delta^{\mu\nu}=0\,, \quad 
    u_\mu q^\mu =0\,,\quad 
    u_\mu \pi^{\mu\nu} = 0\,.
\ee
Truncated at $f^{(1)}$, the dissipative quantities $\nu^\mu$, $\Pi$ and $\pi^{\mu\nu}$ are linear in the gradients of $T$, $\mu$ and $u^\mu$ and give the relativistic Navier--Stokes equations.

The equations of motion of the fluid follow from the conservation laws, which we report here for completeness. The fluid exchanges energy and momentum with the scalar field, and Eqs.~\eqref{eq:eom_FVB+PP} and~\eqref{eq:Tmunu_cons} give
\be\label{eq:app_fluid_cons}
    \partial_\mu T_{\rm f}^{\mu\nu} = -\partial_\mu T_{\phi}^{\mu\nu} = \mathcal{F}\,\partial^\nu\phi\,, \qquad
    \mathcal{F} \equiv \sum_i \pd_\phi m_i^2(\phi)\, \mathcal{I}_i(f_i)\,,
\ee
while a conserved particle number obeys $\partial_\mu n^\mu = 0$, Eq.~\eqref{eq:n_cons}. We denote the comoving derivative by $D \equiv u^\mu\partial_\mu$, the spatial gradient by $\nabla^\mu \equiv \Delta^{\mu\nu}\partial_\nu$ and the expansion rate by $\theta \equiv \partial_\mu u^\mu$. Inserting the decomposition~\eqref{eq:fluid_general} and projecting Eq.~\eqref{eq:app_fluid_cons} along $u_\nu$ and orthogonally to it with $\Delta^{\alpha}{}_{\nu}$, we obtain
\begin{subequations}\label{eq:app_eom_dissipative}
\begin{align}
    & D\rho + (\rho + p + \Pi)\,\theta + \partial_\mu q^\mu - q^\mu D u_\mu - \pi^{\mu\nu}\partial_\mu u_\nu = \mathcal{F}\, D\phi \,, \label{eq:app_eom_energy}\\
    & (\rho + p + \Pi)\, D u^\alpha - \nabla^\alpha (p + \Pi) + \Delta^{\alpha}{}_{\nu}\,\partial_\mu \pi^{\mu\nu} \nonumber\\
    & \qquad\qquad\qquad\qquad\,\,\, + \Delta^{\alpha}{}_{\nu}\, D q^\nu + q^\alpha\theta + q^\mu\partial_\mu u^\alpha = \mathcal{F}\,\nabla^\alpha\phi \,, \label{eq:app_eom_momentum}\\
    & D n + n\theta + \partial_\mu \nu^\mu = 0 \,. \label{eq:app_eom_n}
\end{align}
\end{subequations}
These are the energy conservation equation, the relativistic Euler equation generalised by the dissipative terms, and the continuity equation for the particle number. They hold for any choice of $u^\mu$ and contain all the quantities of the decomposition~\eqref{eq:fluid_general}. The right-hand sides give the energy and the momentum that the fluid exchanges with the scalar field, and they vanish wherever $\phi$ is constant. Splitting $f_i = f_{{\rm eq},i} + \delta f_i$ and using Eq.~\eqref{eq:I_term} gives $\mathcal{F} = -\pd_\phi p + \sum_i \pd_\phi m_i^2(\phi)\, \mathcal{I}_i(\delta f_i)$. The first term is the force in equilibrium and the second term is the friction discussed in Appendix~\ref{app:entropy}. In LTE the dissipative quantities and the friction vanish, and Eqs.~\eqref{eq:app_eom_dissipative} are equivalent to the perfect-fluid equations~\eqref{eq:eom_fluid} and~\eqref{eq:eom_fluid_n}, which are written for a spherically symmetric flow. Out of equilibrium the system is closed by the equation of state and by constitutive relations for $\nu^\mu$, $\Pi$ and $\pi^{\mu\nu}$, such as the first-order relations mentioned above.

So far, $u^\mu$ has not been specified and the decomposition of $n^\mu$ and $T^{\mu\nu}$ into equilibrium and dissipative parts is ambiguous. To remove this freedom, we must fix $u^\mu$. To this aim, we will use the Landau frame\footnote{There are also Eckart's frame~\cite{Eckart:1940te} and the Tsumura--Kunihiro--Ohnishi frame~\cite{Tsumura:2006hnr}. In Eckart's frame, the 4-velocity is fixed in the direction of the particle flow $ u^{\mu} = n^\mu/\sqrt{n^\nu n_\nu}$, so that $\nu^\mu = 0$. So, we would have heat flux $q^{\mu}$ instead of particle diffusion $\nu^\mu$.} in which the 4-velocity is fixed in the direction of the energy flow $T_{\rm f}^{\mu\nu}u_\nu = \rho\, u^{\mu}$ which implies that $q^\mu = 0$ but $\nu^\mu \neq 0$. In this frame the terms with $q^\mu$ drop out of Eqs.~\eqref{eq:app_eom_dissipative} and the two moments take the form of Eq.~\eqref{eq:fluid_Landau}, where $\tau^{\mu\nu} \equiv -\Pi\Delta^{\mu\nu} + \pi^{\mu\nu}$ collects the dissipative terms. In the special case when the system is in equilibrium (perfect fluid), the viscosity and diffusion terms are zero and, with the enthalpy density $w=\rho+p$, we have
\begin{subequations}
\begin{align}
    n_{\rm eq}^\mu 
    &= n u^\mu\,, 
    \\
    T_{\rm eq}^{\mu\nu} 
    &= w u^\mu u^\nu - pg^{\mu\nu}\, . 
\end{align}
\end{subequations}

Another important quantity describing the fluid is the entropy flux density~\cite{Israel:1979wp, Muronga:2003ta}
\be\label{eq:app_entropy_flux_density}
    s^\mu 
    = \frac{1}{T}T_{\rm f}^{\mu\nu}u_\nu - \frac{\mu}{T}n^\mu + \frac{p}{T} u^\mu 
    = su^\mu - \frac{\mu}{T}\nu^\mu \,,
\ee
where $s = (\rho+p)/T - \mu n/T$. We see that entropy is carried by the fluid flow $s u^\mu$, with a contribution from particle diffusion. This form is valid to first order in $\delta f$.

\subsection{Sources of entropy}
\label{app:entropy}

In the smooth parts of the profile the plasma is in LTE and $\phi$ is constant, so entropy is conserved and its production can happen only at the discontinuities (the wall and the shock front). This follows from the conservation of the energy-momentum tensor
\bea
\label{eq:derivation_of_entropy_conservation}
    0 
    & = u_\beta \partial_\alpha \left(T^{\alpha\beta}_{\phi} + T^{\alpha\beta}_{\rm eq} + \tau^{\alpha\beta}\right) \\
    & = - u^\beta (\partial_\beta\phi) \dv{m^2(\phi)}{\phi} \mathcal{I}(\delta f) + T\partial_\beta(s u^\beta) + \mu \partial_\beta(n u^\beta) + u_\beta \partial_\alpha \tau^{\alpha \beta}\,.  
\eea
In equilibrium, and using Eq.~\eqref{eq:I_term}, we arrive at $T\partial_\alpha (su^\alpha) + \mu \partial_\alpha(nu^\alpha) = 0$. When we further set $\mu=0$, i.e.\ no conserved charge, or assume number conservation, we obtain entropy conservation, $\partial_\alpha (su^\alpha)= 0$. The result can be easily generalised to multiple fields. Using the definition of the entropy flux density, Eq.~\eqref{eq:app_entropy_flux_density}, and number conservation, $\partial_\mu(n u^\mu + \nu^\mu)=0$, we find  
\bea\label{eq:entropy_balance}
    \partial_\beta s^\beta 
    &= \partial_\beta\left(su^\beta - \frac{\mu}{T}\nu^\beta\right) 
    \\
    & = - \nu^\beta\partial_\beta\left(\frac{\mu}{T}\right)  - \frac{1}{T}u_\beta \partial_\alpha \tau^{\alpha \beta} + \frac{1}{T}u^\beta (\partial_\beta\phi) \dv{m^2(\phi)}{\phi} \mathcal{I}(\delta f) \,.
\eea

Using $u_\beta \tau^{\alpha\beta}=0$, the second term equals $\frac{1}{T}\tau^{\alpha\beta}\partial_\alpha u_\beta = \frac{1}{T}\left(-\Pi\theta + \pi^{\alpha\beta}\partial_{\langle\alpha}u_{\beta\rangle}\right)$, with $\theta = \partial_\mu u^\mu$ and $\partial_{\langle\alpha}u_{\beta\rangle}$ the symmetric, traceless and transverse part of the velocity gradient (shear tensor). At first order in $\delta f$ each of the diffusion, bulk and shear terms is non-negative on its own. For general $\delta f$ this is no longer guaranteed term by term, and only the second law for the total, $\partial_\beta s^\beta\geq 0$, applies.

In the rest frame of a discontinuity and neglecting its curvature, all quantities depend only on the normal coordinate $z$, which increases from the state behind it ($-$) to the state ahead ($+$). Integrating Eq.~\eqref{eq:entropy_balance} across the layer with $u^\mu=\tilde\gamma(1,0,0,-\tilde v)$ and $u_\beta\tau^{z\beta}=0$ gives the entropy produced per unit area and time
\bea\label{eq:Delta_sz}
    \Delta s
    &\equiv (s\tilde\gamma\tilde v)_{-} - (s\tilde\gamma\tilde v)_{+}
    \\
    &\simeq \int\limits_{z_-}^{z_+} \td z \left[ - \nu^z\,\partial_z\!\left(\frac{\mu}{T}\right) + \frac{\tilde\gamma}{T}\,\tau^{zz}\,\partial_z \tilde v - \frac{\tilde\gamma\tilde v}{T}\, \dv{m^2(\phi)}{\phi}\,(\partial_z\phi)\, \mathcal{I}(\delta f) \right]\,,
\eea
where $\nu^z$ and $\tau^{zz}$ are the components normal to the layer in this frame. The first two terms describe particle diffusion and viscosity. The last term arises from the force exerted by the scalar field and is present only at the bubble wall. The integrand is valid to first order in $\delta f$. The second law, $\Delta s\geq 0$, holds for any $\delta f$ by the $H$-theorem for the kinetic entropy current~\cite{DeGroot:1980dk, cercignani2002relativistic}.

\paragraph{Friction at the wall.}

Friction originates from the deviation of the particle distributions from equilibrium, which is estimated by solving the Boltzmann equations~\cite{Liu:1992tn, Moore:1995ua, Moore:1995si, Laurent:2020gpg, Laurent:2022jrs, Dorsch:2021nje, Dorsch:2023tss, Ekstedt:2024fyq}. Ignoring viscosity and particle diffusion, hydrodynamical simulations often adopt an effective dissipative term that is proportional to the derivative of the field along the fluid velocity,~\cite{Ignatius:1993qn, Kurki-Suonio:1995yaf, Kurki-Suonio:1996gkq, Krajewski:2023clt, Krajewski:2024zxg}
\be
    \mathcal{I}(\delta f) \propto u^\beta \partial_\beta \phi\,,
\ee
which generates entropy at the wall as a result of Eq.~\eqref{eq:entropy_balance}. Its coefficient has been fixed by matching to the wall velocities of microscopic calculations for the Standard Model~\cite{Kurki-Suonio:1996gkq, Huber:2013kj}. A comparison with the Boltzmann treatment showed that the term describes thick slow walls well but fails near the speed of sound~\cite{Konstandin:2014zta}. More recently, it was found to be marginally justified for a Standard-Model-like plasma~\cite{Ekstedt:2025awx} and to reproduce the wall velocities of the full Boltzmann treatment when its coefficient is scaled with the transition strength~\cite{Krajewski:2026kcm}. The term enters the equations of motion as
\be\label{eq:friction}
    \partial_\mu T^{\mu\nu}_{\phi} = -\partial_\mu T^{\mu\nu}_{\rm f} = \partial^\nu\phi\,\pd_\phi p - \eta(\phi) u^\mu \partial_\mu \phi \partial^\nu \phi \,. 
\ee
Here $\eta$ is in general a function of $\phi$. For particles whose masses scale as $m\propto\phi$, the Boltzmann treatment gives $\eta = \eta_\phi \phi^2$ with $\eta_\phi\sim 1/T$ approximately constant~\cite{Huber:2013kj, Ekstedt:2025awx}.
Ref.~\cite{Krajewski:2026kcm} finds that this form with the coefficient from kinetic theory significantly overestimates the friction and that $\eta$ varies across the wall.
In the kinetic treatments, the deviation from equilibrium inside the wall is parametrised by perturbations of the chemical potential, the temperature and the velocity of each species (the fluid Ansatz), and the chemical-potential perturbation relaxes only through number-changing processes. The conserved particle number considered here corresponds to the limit in which this relaxation is absent.
In the model of Eq.~\eqref{eq:friction} the fluid is otherwise perfect, and the last term of Eq.~\eqref{eq:Delta_sz} gives the jump of the entropy flux across the wall,
\be\label{eq:Delta_sz_friction}
    \Delta s_w
    = \int\limits_{z_-}^{z_+} \td z\, \frac{\eta}{T}(u^\mu\partial_\mu \phi)^2\,
    = \int\limits_{z_-}^{z_+} \td z\, \frac{\eta}{T}\,\tilde\gamma^2\tilde v^2\,(\partial_z \phi)^2\,,
\ee
so the jump is non-negative for $\eta\geq 0$.

Recently it was also proposed that scalar field fluctuations produce additional entropy at the wall even in the limit where friction goes to zero~\cite{Eriksson:2025owh}. Whichever mechanism produces it, the entropy generated at the wall enters our analysis only through the total entropy jump across the wall, $\Delta s_w$. Our results therefore do not depend on the microphysics and it is enough to fix the entropy production to completely close the matching conditions.

\paragraph{Entropy production at the shock front.}

The friction term above acts only where the scalar field changes, so it does not describe the shock front. The shock front nevertheless produces entropy, as follows from the matching conditions alone. For a number-conserving gas of massless Boltzmann particles without a radiation bath ($g_*=0$) outside the bubble, which gives $w/n = 4T$ and $\tilde{v}_+ \tilde{v}_- = c_s^2 = 1/3$, one finds\footnote{For Bose--Einstein and Fermi--Dirac statistics, Eq.~\eqref{eq:shock_mu} is replaced by
\be\label{eq:shock_quantum}
    \mathcal{G}_\sigma\!\left(e^{\mu_-/T_-}\right)
    = \left(\frac{1-9\xi_{\rm sh}^2}{27\xi_{\rm sh}^4(\xi_{\rm sh}^2-1)}\right)^{1/3} \mathcal{G}_\sigma\!\left(e^{\mu_+/T_+}\right)\,, \qquad
    \mathcal{G}_\sigma(z) \equiv \frac{{\rm Li}_4(\sigma z)/\sigma}{\left[{\rm Li}_3(\sigma z)/\sigma\right]^{4/3}}\,.
\ee
The function $\mathcal{G}_\sigma\propto w/n^{4/3}$ increases with $s/n$, so the shock front produces entropy for any statistics. For $\sigma\to 0$, $\mathcal{G}_\sigma\to z^{-1/3}$ and Eq.~\eqref{eq:shock_mu} is recovered.}
\be\label{eq:shock_mu}
    \frac{\mu_+}{T_+} - \frac{\mu_-}{T_-} = \ln\!\left(\frac{1-9\xi_{\rm sh}^2}{27\xi_{\rm sh}^4(\xi_{\rm sh}^2-1)}\right) > 0\,,
\ee
for $1/\sqrt{3} < \xi_{\rm sh} < 1$, which always holds because the shock front moves faster than the speed of sound, $c_s = 1/\sqrt{3}$, of the massless plasma in front of it. Entropy is produced if and only if $\mu_+/T_+ > \mu_-/T_-$, implying that it is produced at every shock front. Close to the speed of sound, the right-hand side of Eq.~\eqref{eq:shock_mu} behaves as $12\sqrt{3}\,(\xi_{\rm sh}-c_s)^3$, in agreement with the classic result that the entropy jump of a weak shock is of third order in its strength~\cite{landau1959fluidmechanics}. 

Without number conservation, that is, for radiation with $\mu=0$ and $s\propto T^3$, the matching conditions give
\be\label{eq:shock_radiation}
    \frac{(s\tilde\gamma\tilde v)_{{\rm sh},-}}{(s\tilde\gamma\tilde v)_{{\rm sh},+}}
    = \left(\frac{1-9\xi_{\rm sh}^2}{27\xi_{\rm sh}^4(\xi_{\rm sh}^2-1)}\right)^{1/4} > 1\,,
\ee
so that the shock front produces entropy in that case as well. For $\mu=0$ the discontinuity of $s\tilde\gamma\tilde v$ at the shock front was noted in Refs.~\cite{Ai:2023see, Yuwen:2024hme} and found to be numerically small in Ref.~\cite{Ai:2023see}.
At the shock front the scalar field is constant and the entropy is produced by the diffusion and viscosity terms of Eq.~\eqref{eq:Delta_sz}. Resolving the structure of the shock front requires these dissipative terms in the fluid equations and is left for future work.

\paragraph{Total entropy production of the bubble.}

The second law of thermodynamics establishes that $\partial_\mu s^\mu \geq 0$ for a closed system. The total entropy production can be calculated by integrating the entropy density $s^0$ over the whole space. Outside the thin layers $\delta f$ is negligible, so $s^0 = \gamma s$ there, and the total entropy is $S = \int \gamma s\, \td^3x$. Since the profile depends on $t$ only through $\xi$, its time derivative is given as 
\be
    \dot{S} 
    = \int \partial_t(\gamma s)\td^3 x 
    = -4\pi\left(\frac{r_w}{v_w}\right)^2 \int^{1}_0 \partial_\xi(\gamma s) \xi^3 \td\xi\,. 
\ee
The derivative $\partial_\xi(\gamma s)$ contains delta functions at the discontinuities, which are included in the integral. When integrating over $\xi$, we do not need to account for the causally disconnected region at $\xi > 1$. After some rearrangement we find
\be \label{eq:S_production}
    \frac{\dot{S}}{4\pi r_w^2} = -\frac{1}{v_w^2} \int\limits_{0}^{1}\partial_{\xi}(\gamma s)\xi^3 \td\xi = {\rm const}\,,
\ee
which shows that, for a stationary profile, the entropy production per unit bubble area remains constant.

Between the discontinuities the fluid is ideal, and $\partial_\mu(su^\mu)=0$ holds both with number conservation and with $\mu=0$. In terms of $\xi$ this reads $\xi^3\partial_\xi(\gamma s) = \partial_\xi(\xi^2\gamma s v)$. The smooth parts of the integral Eq.~\eqref{eq:S_production} therefore cancel, and only the jumps at the fronts remain. This gives
\be\label{eq:Sdot_fronts}
    \frac{\dot S}{4\pi r_w^2}
    = \frac{\Delta s_w}{\gamma_w} + \frac{\xi_{\rm sh}^2}{\xi_{w}^2}\frac{\Delta s_{\rm sh}}{\gamma_{\rm sh}}\,,
\ee
where $\gamma_j = 1/\sqrt{1-\xi_j^2}$ is the time dilation factor between the rest frame of the front and the plasma frame, and $\Delta s_j = (s\tilde\gamma\tilde v)_{j,-} - (s\tilde\gamma\tilde v)_{j,+}$ is the jump of the entropy flux in the rest frame of the front $j\in\{w,{\rm sh}\}$, Eq.~\eqref{eq:Delta_sz}. The shock term is absent for detonations. Each term thus consists of the difference between the entropy fluxes leaving and entering the front, in the front's rest frame.
The geometric factor $\xi_j^2/\xi_w^2$ corresponds to the area of the front relative to the wall. This factor is 1 at the wall since $\xi_w = v_w$, and larger than 1 at the shock front since $\xi_{\rm sh} > \xi_{w}$. In terms of the logarithmic jumps $C_j$ defined in Eq.~\eqref{eq:C_f}, this gives Eq.~\eqref{eq:Sdot_C}.

\section{Numerical methodology for stationary states}
\label{app:numerics}

We solve the fluid equations \eqref{eq:fluid_v}--\eqref{eq:fluid_n} between the discontinuities and connect the pieces with the matching conditions \eqref{eq:matching_equation_1}--\eqref{eq:matching_equation_3} at the bubble wall. The code used is for the numerical estimates is available at \href{https://github.com/vasarm/ChemicalBubble.git}{https://github.com/vasarm/ChemicalBubble.git}.\footnote{The data for Figs.~\ref{fig:lte_wall_velocity}--\ref{fig:Efficiency_factor} is available at \href{https://doi.org/10.5281/zenodo.24829654}{https://doi.org/10.5281/zenodo.24829654}.}
The boundary conditions are fixed by $v(\xi=0)=0$ and an undisturbed plasma far ahead of the wall, $v(\xi=1)=0$, $T(\xi=1)=T_n$ and $\mu(\xi=1)=\mu_n$. The profiles are discontinuous, so we cannot integrate from $\xi=0$ or $\xi=1$. Instead, we start at the wall and impose the boundary conditions through the matching conditions. In addition, our equation of state for bosons is defined only for $\mu<m$ and has no condensate. A solution that would need $\mu_-\geq m$ behind the wall is therefore flagged and discarded. By Sec.~\ref{sec:composition}, such solutions would violate the second law at the wall.

For numerical studies, we express the fluid equations in terms of $T$ and $\mu$, as the speed of sound $c_s$ can be analytically expressed through these variables (see Eq.~\eqref{eq:cs2_s/n}). The fluid equations then become
\begin{subequations}\label{eq:app_fluid_Tmu}
\begin{align}
    \partial_\xi v 
    = & \frac{2v}{\xi \gamma^2} \frac{1}{1-\xi v}\left(\frac{\tilde{v}^2}{c_s^2}-1\right)^{-1}\,,
    \\
    \partial_\xi T = & \frac{a_{T}}{c_s^2} \gamma^2\tilde{v}\partial_\xi v\,,\label{eq:app_fluid_T}
    \\
    \partial_\xi \mu = & \frac{a_{\mu}}{c_s^2} \gamma^2\tilde{v}\partial_\xi v\,,\label{eq:app_fluid_mu}
\end{align}
\end{subequations}
where we defined
\be
    a_{T} \equiv \frac{s p_{,\mu\mu}-n p_{,T\mu}}{p_{,TT} p_{,\mu\mu}-p_{,T\mu}^2}\,, \quad
    a_{\mu} \equiv \frac{n p_{,TT}-s p_{,T\mu}}{p_{,TT} p_{,\mu\mu}-p_{,T\mu}^2} \,.
\ee
Note that the speed of sound can be reconstructed from these coefficients,
\be
    c_s^2= \frac{s}{w} a_T + \frac{n}{w}  a_\mu\,.
\ee

\subsection{Reduction of the problem}
\label{app:reduction}

The unknowns of a hybrid profile and the equations that determine them are listed in Table~\ref{tab:counting_dof}. The system is closed by either fixing the wall velocity or specifying a model of entropy production.
\begin{table}[!t]
    \centering
    \begin{tabularx}{\textwidth}{l|>{\centering\arraybackslash}X>{\centering\arraybackslash}X}
        \hline
        Location & Unknowns & Equations \\
        \hline
        Wall & $T_\pm,\, v_\pm,\, v_w\ (,\, \mu_\pm)$ & 2 matching $(+1)$, $\tilde v_-=c_{s,-}$ \\
        Shock & $\xi_{\rm sh},\, v_{\rm sh},\, T_{\rm sh}\ (,\, \mu_{\rm sh})$ & 2 matching $(+1)$ \\
        Wall to shock & -- & 2 fluid equations $(+1)$ \\
        Rarefaction wave & $\xi_r,\, T_r\ (,\, \mu_r)$ & 2 fluid equations $(+1)$ \\
        \hline
        Total & $10\ (14)$ & $9\ (13)$ \\
        \hline
    \end{tabularx}
    \caption{Unknowns and equations for a hybrid profile (see Fig.~\ref{fig:profile_explanation}). Quantities in parentheses apply only with number conservation. We require one additional equation to close the system. A similar result exists for deflagrations and detonations.}
    \label{tab:counting_dof}
\end{table}

Behind the wall, no shooting is needed. Either the fluid is at rest (deflagration), or it forms a rarefaction wave (hybrid, detonation). In a rarefaction wave, integrating Eq.~\eqref{eq:fluid_v} inward from the wall, $v$ decreases monotonically and vanishes at the point where $\xi$ reaches the local sound speed $c_{s,-}$, and $v=0$ from there to the centre, so $v(\xi=0)=0$ holds automatically.

Ahead of the wall, a detonation leaves the plasma undisturbed, $(\tilde v_+, T_+, \mu_+) = (v_w, T_n, \mu_n)$. For deflagrations and hybrids, the plasma between the wall and the shock is set in motion. In Appendix~\ref{app:shock} we show that the state just ahead of the wall, $(T_+,\mu_+)$, is then fixed by $\tilde v_+$ alone. Behind a deflagration the fluid is at rest, $\tilde v_- = v_w$, while a hybrid moves at the speed of sound relative to the wall, $\tilde v_- = c_{s,-}(T_-,\mu_-)$. For given $v_w$ and $\Delta V_0$, each profile type is left with as many unknowns as there are matching conditions at the wall.

\subsection{Fluid between the wall and the shock}
\label{app:shock}

In the symmetric phase the plasma is massless, so the speed of sound $c_s^2 = 1/3$ does not depend on $T$ or $\mu$. Eq.~\eqref{eq:fluid_v} then decouples from the thermodynamic variables. We integrate it in the parametric form
\be
    \frac{\td\xi}{\td\lambda} = \xi(1-\xi v)\left(\tilde v^2 - c_s^2\right)\,,
    \qquad
    \frac{\td v}{\td\lambda} = 2v\,c_s^2\left(1-v^2\right)\,,
    \label{eq:app_tau}
\ee
together with the equations for $T$ and $\mu$, Eqs.~\eqref{eq:app_fluid_T} and~\eqref{eq:app_fluid_mu}. Eq.~\eqref{eq:app_tau} reproduces Eq.~\eqref{eq:fluid_v}, but it stays regular at $\tilde v = c_s$, where $\td\xi/\td\lambda$ vanishes. We numerically integrate from the wall, $\xi = v_w$, $v = v_+$ and stop at the shock front.

At the shock, the plasma ahead is at rest, so the front moves into it with velocity $\xi_{\rm sh}$. The matching conditions \eqref{eq:matching_equation_1} and \eqref{eq:matching_equation_2} with $\Delta V_0 = 0$ and $p = \rho/3$ on both sides give $\tilde v_{{\rm sh},-}\tilde v_{{\rm sh},+} = c_s^2$, where the tilde now denotes the rest frame of the shock. The shock front is therefore located where
\be
    \tilde v(\xi_{\rm sh}, v_{\rm sh})\, \xi_{\rm sh} = c_s^2\,.
    \label{eq:app_shock_position}
\ee
The left-hand side of Eq.~\eqref{eq:app_shock_position} equals $\tilde v_+ v_w$ at the wall, so a shock ahead of the wall exists only for
\be
    \tilde v_+ v_w < c_s^2\,,
    \label{eq:app_shock_bound}
\ee
which bounds the free velocity of deflagrations and hybrids. Across the shock, the enthalpy and number density jump by
\be
    \frac{w_{\rm sh}}{w_n} = \frac{\xi_{\rm sh}^2 - c_s^4}{c_s^2(1-\xi_{\rm sh}^2)}\,,
    \qquad
    \frac{n_{\rm sh}}{n_n} = \frac{\xi_{\rm sh}\sqrt{\xi_{\rm sh}^2 - c_s^4}}{c_s^2\sqrt{1-\xi_{\rm sh}^2}}\,,
    \label{eq:app_shock_jump}
\ee
where the subscript ${\rm sh}$ denotes the state just behind the shock front.

Between the wall and the shock, Eq.~\eqref{eq:fluid_p} with constant $c_s$ gives $\td\ln w = (1+c_s^{-2})\gamma^2\tilde v\,\td v$, so
\be
    \frac{w_+}{w_{\rm sh}}
    = \exp\left( \,\int\limits_{v_{\rm sh}}^{v_{+}}\td v\left(1+\frac{1}{c_s^2}\right)\gamma^2\frac{\xi(v) - v}{1-\xi(v) v} \right) \,,
\ee
and Eqs.~\eqref{eq:fluid_n},~\eqref{eq:fluid_v} likewise fix $n_+/n_{\rm sh}$, resulting in
\be
    \frac{n_+}{n_{\rm sh}}
    = \left(\frac{w_+}{w_{\rm sh}}\right)^{1/(1+c_s^2)}\,.
\ee
Since all species are massless in the symmetric phase ($c_s^2=1/3$), $w/n^{4/3}$ depends only on $\mu/T$. Therefore $\mu/T$ is constant between the wall and the shock, and $T_+/T_{\rm sh}=(w_+/w_{\rm sh})^{1/4}$. The ratios $w_+/w_{\rm sh}$ and $n_+/n_{\rm sh}$ depend only on the velocity profile, which in turn depends only on $\tilde v_+$. In practice, we therefore integrate Eq.~\eqref{eq:app_tau} once with placeholder values $(T_n,\mu_n)$ at the wall, read off the two ratios, and combine them with Eq.~\eqref{eq:app_shock_jump}:
\be
    w_+ = w_n\,\frac{w_{\rm sh}}{w_n}\,\frac{w_+}{w_{\rm sh}}\,,
    \qquad
    n_+ = n_n\,\frac{n_{\rm sh}}{n_n}\,\frac{n_+}{n_{\rm sh}}\,.
\ee
Finally, we invert $w(T_+,\mu_+) = w_+$ and $n(T_+,\mu_+) = n_+$. Without number conservation only $w_+$ is needed. The outcome is a map $\tilde v_+ \mapsto (T_+,\mu_+)$, which reduces the shooting to the single velocity $\tilde v_+$.

\subsection{Solving the matching conditions at the wall}
\label{app:solve}

We write the matching conditions at the wall as dimensionless residuals, normalised by the quantities ahead of the wall:
\begin{align}
    f_1 &= \frac{w_-}{w_+}\tilde v_-\tilde\gamma_-^2 - \tilde v_+\tilde\gamma_+^2\,,\\
    f_2 &= \frac{w_-}{w_+}\tilde v_-^2\tilde\gamma_-^2 - \tilde v_+^2\tilde\gamma_+^2 + \frac{p_- - p_+ + \Delta V_0}{w_+}\,,\\
    f_3 &= \frac{n_-}{n_+}\tilde v_-\tilde\gamma_- - \tilde v_+\tilde\gamma_+\,,
\end{align}
with $f_3$ only under number conservation. We measure the distance from a solution by
\be
    L = \frac12\left(f_1^2 + f_2^2 + f_3^2\right)\,.
\ee
The solution is found in up to three stages. We do not try to resolve all possible roots and return the result once the solution has been found. 

\paragraph{Minimisation.}
For deflagrations and hybrids, we minimise $L$ over $\tilde v_+ \in (0, \min(v_w, c_{s,+}^2/v_w))$, see Eq.~\eqref{eq:app_shock_bound}. For each trial $\tilde v_+$, Appendix~\ref{app:shock} gives $(T_+,\mu_+)$. The state behind the wall, $T_-$ (and $\mu_-$), then follows from the matching conditions at fixed $\tilde v_- = v_w$ for deflagrations, and together with $\tilde v_- = c_{s,-}(T_-,\mu_-)$ for hybrids. Thus $L$ becomes a function of $\tilde v_+$ alone. We minimise with the constraints $\tilde v_+ v_w < c_{s,+}^2$, Eq.~\eqref{eq:app_shock_bound}, and, for hybrids, $c_{s,-} \le v_w$. Trial points for which Eq.~\eqref{eq:app_shock_position} has no solution receive a large penalty. For detonations, we minimise $L$ directly over $(\tilde v_-, T_-, \mu_-)$ with $0 \le \tilde v_- \le v_w$ and the constraint $\tilde v_-^2 > c_{s,-}^2$. 

\paragraph{Refinement.}
We then solve the matching conditions exactly as a system of two equations in two unknowns, $F(v_{\rm free}, T_-) = 0$, where $v_{\rm free}$ is the velocity not fixed by the profile type: $\tilde v_-$ for detonations and $\tilde v_+$ for deflagrations and hybrids. Under number conservation, $\mu_-$ is eliminated through $f_1 = 0$. This leaves $F = (f_2, f_3)$. Without number conservation, $F = (f_1, f_2)$. Starting from the minimiser's result, we solve $F = 0$ by bounded least squares and accept the root if the residuals vanish to numerical precision and the constraints of the profile type hold. Otherwise, the minimiser's result is kept. 

\paragraph{Root search.}
If $L$ is still above the convergence threshold after refinement, we search for roots of $F$ in a bounded rectangle of the $(v_{\rm free}, \ln T_-)$ plane using winding numbers. The winding number of $F$ along the boundary of a box counts the roots inside with their orientation, so a nonzero winding number proves that a root is inside. We tile the rectangle into $N\times N$ boxes with $N=4$ and solve $F = 0$ by bounded least squares inside every box with nonzero winding number. If that solve does not converge, the box is subdivided again, up to a fixed depth. A zero winding number proves nothing, because roots can cancel pairwise. We found that boxes with zero winding number rarely contained a root, except where their boundary passes through unphysical regions. Such boxes are subdivided as well.

\bibliographystyle{JHEP}
\bibliography{bubble}

\end{document}